\documentclass[twocolumn,prd,floatfix,preprintnumbers,a4paper,nofootinbib,superscriptaddress]{revtex4-2}
\usepackage[utf8]{inputenc}
\usepackage[T1]{fontenc}
\usepackage{amsmath,amssymb}
\usepackage{amsfonts}
\usepackage{bm}
\usepackage{courier}
\usepackage{graphics}
\usepackage{graphicx}
\usepackage{braket}
\usepackage{comment}
\usepackage{float}
\usepackage[normalem]{ulem}
\usepackage[mathscr]{euscript}
\usepackage{acronym}
\usepackage[caption=false]{subfig}
\usepackage{multirow}
\usepackage[usenames,dvipsnames,table,xcdraw]{xcolor}
\usepackage[colorlinks, pdfborder={0 0 0}]{hyperref} 
\usepackage[nameinlink,capitalise]{cleveref}
\usepackage{tensor}
\usepackage{verbatim}
\usepackage{wrapfig}
\usepackage{soul}

\graphicspath{{fig/}}

\begin{document}
\title{Multichannel ringdown spectroscopy with greybody factors}

\author{Romeo Felice Rosato}
\affiliation{Dipartimento di Fisica, Sapienza Università di Roma \& INFN, Sezione di Roma, Piazzale Aldo Moro 5, 00185, Roma, Italy}

\author{Paolo Pani}
\affiliation{Dipartimento di Fisica, Sapienza Università di Roma \& INFN, Sezione di Roma, Piazzale Aldo Moro 5, 00185, Roma, Italy}

\begin{abstract}
Greybody factors of Kerr black holes accurately describe the frequency-domain ringdown amplitude of binary black-hole mergers, forming the basis of the recently proposed \textsc{GreyRing} model for ringdown analyses. Here we extend this framework to multiple angular channels. First, we perform a multimode frequency-domain analysis of GW250114 including the $(4,4)$ multipole alongside the dominant $(2,2)$ one. Including the $(4,4)$ multipole yields Bayes factors $\log_{10}\mathcal{B}\simeq0.5$--$1.45$ for lower frequency cutoffs between $120$ and $160\,$Hz. When the two multipoles are given independent remnant parameters, the mass and spin inferred from the $(4,4)$ are broad but consistent with those from the $(2,2)$. Second, we incorporate the spin-induced mixing between spin-weighted spherical and spheroidal harmonics. The mixing matrix is completely fixed by the remnant mass and spin and introduces no additional free parameters. Including the mixing reduces the mismatch between the model and the spherical $(3,2)$ and $(4,3)$ multipoles from ${\cal O}(10^{-2})$ to ${\cal O}(10^{-5})$ and ${\cal O}(10^{-4})$, respectively. Finally, we discuss a reflectivity-enhanced mixing mechanism for highly spinning remnants, where a subdominant spheroidal mode leaves a visible imprint on the high-frequency spectrum of the dominant spherical $(2,2)$ multipole.
\end{abstract}

\maketitle
\section{Introduction}

The final stage of a binary black-hole coalescence, the ringdown, is dominated by the relaxation of the remnant toward a stationary Kerr black hole~\cite{Vishveshwara:1970zz,Press:1971wr,Chandrasekhar:1975zza}. In the linear regime the signal is commonly described as a superposition of quasinormal modes~(QNMs), whose complex frequencies are uniquely determined by the remnant mass and spin~\cite{Kokkotas:1999bd,Berti:2009kk}. Measuring two or more QNMs therefore provides a direct test of the Kerr nature of the remnant, a program known as black-hole spectroscopy~\cite{Dreyer:2003bv,Berti:2005ys,Berti:2025hly}. Since the first detection~\cite{LIGOScientific:2016aoc}, ringdown analyses of real events have been performed with increasing sophistication~\cite{Isi:2019aib,Capano:2021etf}, and the exceptionally loud event GW250114 has recently enabled the most precise spectroscopic tests to date~\cite{LIGOScientific:2025rid,LIGOScientific:2025wao}.

QNM-based ringdown models face, however, a number of well-known difficulties. The QNM superposition is not complete, the choice of starting time is degenerate with the inclusion of overtones~\cite{Giesler:2019uxc,Cheung:2023vki}, nonlinear effects can contribute to the signal~\cite{Cheung:2023vki}, and the overtone spectrum is unstable under small perturbations of the effective potential~\cite{Nollert:1996rf,Barausse:2014tra,Jaramillo:2020tuu,Cheung:2021bol}. These issues motivate complementary descriptions of the post-merger signal based on alternative quantities.

Greybody factors~(GFs) provide such a description. It was recently shown that the spectral amplitude of the ringdown of extreme-mass-ratio and comparable-mass mergers is well captured by the GFs (or, equivalently, by the reflectivity) of the remnant~\cite{Oshita:2022pkc,Oshita:2023cjz,Okabayashi:2024qbz}. Unlike QNM overtones, GFs are stable against small deformations of the potential~\cite{Rosato:2024arw,Oshita:2024fzf}, provide robust observables also for horizonless compact objects~\cite{Rosato:2025byu,Rosato:2025lxb}, and can be used to constrain environmental effects~\cite{Rosato:2024arw}. Reference~\cite{Rosato:2025ulx} showed that the frequency-domain ringdown amplitude of comparable-mass mergers simulated in numerical relativity~(NR) is accurately modeled by the Kerr GFs, supplemented by a smooth source-dependent power law. In Ref.~\cite{Rosato:2026apq} this model, called \textsc{GreyRing}, was extended to include the phase of the reflection amplitude and applied to LIGO-Virgo-KAGRA~(LVK) data, including GW250114, providing novel tests of general relativity~(GR) based on the consistency of the GF description with independent time-domain QNM analyses. The causal structure of the frequency-domain Green's function underlying this approach has been discussed in Ref.~\cite{Rosato:2026moe}.

So far, the \textsc{GreyRing} model has been applied to a single angular channel at a time, most notably to the dominant $(2,2)$ multipole. In this work we extend it to a multichannel framework.

First, we perform a frequency-domain multimode analysis of GW250114, simultaneously including the $(2,2)$ and $(4,4)$ multipoles. The presence of the $(4,4)$ multipole in this event was investigated by the LVK Collaboration with time-domain QNM analyses, which found only a mild preference for its inclusion~\cite{LIGOScientific:2025wao}. Using \textsc{GreyRing}, we find $\log_{10}\mathcal{B}\simeq0.5$--$1.45$ in favor of the $(2,2)+(4,4)$ model for lower frequency cutoffs $120\,\mathrm{Hz}\leq f_{\min}\leq160\,\mathrm{Hz}$, comparable to or larger than the LVK result, although the two values are obtained with different models and are not directly comparable. By assigning independent remnant parameters to the two multipoles, we perform a multimode consistency test of GR, similar in spirit to QNM-based tests~\cite{Brito:2018rfr}, and find mutually consistent measurements of the remnant mass and spin.

Second, we address the spin-induced mixing between spin-weighted spherical and spheroidal harmonics. NR waveforms are decomposed in spherical harmonics, whereas the natural angular basis of Kerr perturbations is given by spin-weighted spheroidal harmonics~\cite{Teukolsky:1973ha}. The mismatch between the two bases is well known to affect QNM fits of subdominant multipoles~\cite{Kelly:2012nd,Berti:2014fga,Cheung:2023vki}. We discuss the properties of the mixing matrix, which is real and orthogonal for real frequencies and depends only on $a\omega$, and how the Kerr reflection operator, diagonal in the spheroidal basis, becomes nondiagonal in $\ell$ in the spherical basis. Since the mixing coefficients are fully determined by the remnant mass and spin, they introduce \emph{no additional free parameters} in \textsc{GreyRing}. We identify two regimes in which mixing is relevant: (i) an amplitude-driven regime, in which a strongly excited spheroidal mode contaminates a weaker spherical multipole with the same $m$ (e.g., the $(2,2)$ mode leaking into the spherical $(3,2)$ multipole), and (ii) a reflectivity-enhanced regime in which, at high remnant spins, the slower decay of higher-$\ell$ reflection amplitudes allows subdominant modes to dominate the high-frequency spectrum of the dominant spherical multipole. Applied to $285$ aligned-spin NR simulations of the SXS catalog~\cite{Scheel:2025jct}, the inclusion of mixing reduces the mismatches of the spherical $(3,2)$ and $(4,3)$ multipoles by two to three orders of magnitude, reaching values smaller than those typically obtained with QNM-based models~\cite{Crescimbeni:2025ytx}, although the two approaches are not directly comparable.

The rest of the paper is organized as follows. In Sec.~\ref{sec:mode_mixing_framework} we review the scattering framework. In Sec.~\ref{sec:multichannel} we present the multichannel \textsc{GreyRing} analysis of GW250114. In Sec.~\ref{sec:mixing} we discuss spherical-spheroidal mixing at real frequencies and its impact on the modeling of NR waveforms. We conclude in Sec.~\ref{sec:conclusions}, while details of the Bayesian analysis and an injection study of the inclination dependence are given in Apps.~\ref{app:bayesiananalysis} and~\ref{app:injections}, respectively.

\emph{Note added.}---While this work was being finalized, Ref.~\cite{Tangphati:2026alx} appeared, which also studies spherical-spheroidal mixing in GF-based models of NR ringdowns. That work focuses on $m=2$, validates the Kerr reflection amplitudes with time-domain Teukolsky evolutions, and tests the mixing on nine SXS simulations through QNM fits and frequency-domain demixing. Our analysis is complementary: we forward-model the spherical multipoles within \textsc{GreyRing} with no additional free parameters, validate this on $285$ simulations and also beyond $m=2$, and identify the reflectivity-enhanced regime in the $(2,2)$ multipole at high spin. Both studies find that GF-based models of the $(3,2)$ multipole must account for leakage from the $(2,2)$ mode. Our analysis also shows that, for rapidly spinning remnants, higher-$\ell$ modes can dominate the high-frequency spectrum of the spherical $(2,2)$ multipole. In the example considered here, the main contribution comes from the $(4,2)$ mode, suggesting a possible interpretation of the high-frequency features reported in Ref.~\cite{Tangphati:2026alx}.

\section{Framework}
\label{sec:mode_mixing_framework}

We consider gravitational perturbations of the Kerr remnant with mass $M$ and angular momentum $J=aM=\chi M^2$, and choose the $z$ axis along the remnant spin. We use geometrized units, $G=c=1$, and adopt the Fourier convention
\begin{equation}
\tilde h_{\ell m}(\omega)=\int_{-\infty}^{+\infty}dt\,e^{i\omega t}h_{\ell m}(t).
\label{eq:fourier_convention}
\end{equation}
In Boyer-Lindquist coordinates, the Kerr metric reads
\begin{align}
&ds^2 = -\left(1-\frac{2Mr}{\Sigma}\right)dt^2 
       + \frac{\Sigma}{\Delta}dr^2 
       - \frac{4Mar\sin^2\theta}{\Sigma}\,dt\,d\phi \notag\\
& + \Sigma\,d\theta^2
       + \left[\frac{(r^2+a^2)^2 - a^2\Delta\sin^2\theta}{\Sigma}\right]
         \sin^2\theta\,d\phi^2 ,
\end{align}
where $\Sigma=r^2+a^2\cos^2\theta$, $\Delta=r^2+a^2-2Mr$, and the horizon is
at $r_+=M+\sqrt{M^2-a^2}$.  Scalar, electromagnetic and gravitational
perturbations are described by the Teukolsky master equation~\cite{Teukolsky:1972my,Teukolsky:1973ha}.  After separation of
variables, the radial function ${}_sZ_{\ell m {\omega}}(r)$ satisfies
\begin{equation}
\begin{split}
&\Delta^{-s}\frac{d}{dr}\left(\Delta^{s+1}\frac{d\,{}_s Z_{\ell m\omega}}{dr}\right)\\&\,\,\,+\Bigg[\frac{K^2-2is(r-M)K}{\Delta}+4is\omega r-\lambda\Bigg]{}_s Z_{\ell m\omega}=0\,,
\end{split}
\label{eq:teukolsky_radial}
\end{equation}
where $K=(r^2+a^2)\omega-am$ and $\lambda$ is the angular separation constant. Introducing the tortoise coordinate through
\begin{equation}
\frac{dr_*}{dr}=\frac{r^2+a^2}{\Delta}\,,
\end{equation}
the physical scattering solution is selected by imposing purely ingoing boundary conditions at the outer horizon,
\begin{equation}
{}_s Z_{\ell m\omega}\sim\Delta^{-s}e^{-ikr_*}\,,\quad k=\omega-m\Omega_H,\quad r\rightarrow r_+\,,
\label{eq:horizon_bc}
\end{equation}
where $\Omega_H=a/(r_+^2+a^2)$ is the angular velocity of the horizon.
At spatial infinity the same solution behaves as
\begin{equation}
{}_s Z_{\ell m\omega}\sim A^{\rm out}_{\ell m\omega}\frac{e^{+i\omega r_*}}{r^{1+2s}}+A^{\rm in}_{\ell m\omega}\frac{e^{-i\omega r_*}}{r}\,.
\label{eq:infinity_bc}
\end{equation}
For gravitational perturbations, $s=-2$, the complex reflection amplitude can be written as~\cite{Teukolsky:1974yv}
\begin{equation}
R_{\ell m}(M\omega,\chi)=\frac{\mathcal C_{\ell m\omega}}{(2M\omega)^4}\frac{A^{\rm out}_{\ell m\omega}}{A^{\rm in}_{\ell m\omega}},
\label{eq:reflection_amplitude}
\end{equation}
where $\mathcal C_{\ell m\omega}$ is the Teukolsky-Starobinsky constant\footnote{Following Ref.~\cite{Teukolsky:1974yv}, we use ${\rm Im}\,\mathcal C_{\ell m\omega}=+12M\omega$ for all modes. Reference~\cite{Tangphati:2026alx} instead adopts ${\rm Im}\,\mathcal C_{\ell m\omega}=12(-1)^{\ell+m}M\omega$, motivated by the parity of the perturbations in the Schwarzschild limit. At finite spin, however, the assignment of the two parity branches to the merger source is not uniquely determined by continuity with the Schwarzschild case. The two prescriptions yield the same reflectivity but, for $\ell+m$ odd, differ by a phase $\Delta\Phi_{\ell m}=2\arctan(12M\omega/D_{\ell m})$, where $D_{\ell m}={\rm Re}\,\mathcal C_{\ell m\omega}$. Since $D_{\ell m}\gg12M\omega$ for the $(3,2)$ and $(4,3)$ modes in the frequency range of interest, this difference is approximately $24M\omega/D_{\ell m}$. At the level of the waveform, this phase difference can be absorbed into the definition of the corresponding source function. Here we retain the prescription of Ref.~\cite{Rosato:2026apq} together with its phenomenological parametrization of the source.} which accounts for the different normalization of ingoing and outgoing fluxes. The corresponding reflection probability is
\begin{equation}
\mathcal R_{\ell m}(M\omega,\chi)=\left|R_{\ell m}(M\omega,\chi)\right|^2.
\label{eq:reflection_probability}
\end{equation}
With this normalization, $\mathcal R_{\ell m}=1$ corresponds to perfect reflection and $\mathcal R_{\ell m}=0$ to perfect absorption. The greybody factor $\Gamma_{\ell m}$ is related to the reflectivity by
\begin{equation}
\mathcal R_{\ell m}(M\omega,\chi)=1-\frac{\omega-m\Omega_H}{\omega}\Gamma_{\ell m}(M\omega,\chi).
\label{eq:greybody_factor}
\end{equation}
Equation~\eqref{eq:greybody_factor} also accounts for superradiant amplification, for which $\mathcal R_{\ell m}>1$ in the range $0<\omega<m\Omega_H$~\cite{Brito:2015oca}.

Note that $R_{\ell m}$ is defined for each $(\ell,m)$ mode of the separated Teukolsky equation, i.e., it is naturally associated with the angular eigenfunctions of the Kerr perturbation problem, namely the spin-weighted \emph{spheroidal} harmonics. This distinction will be important in Sec.~\ref{sec:mixing}.

\section{Multichannel spectroscopy}
\label{sec:multichannel}
 
Following Refs.~\cite{Rosato:2025ulx,Rosato:2026moe}, Ref.~\cite{Rosato:2026apq} introduced a model for each complex multipole of the gravitational-wave signal based on the corresponding reflection amplitude. Specifically, each multipole is modeled as
\begin{equation}\label{eq:fullmodel}
\tilde h_{\ell m}(\omega)=
{MA_{\ell m} \over (M\omega)^{p_{\ell m}}}
R_{\ell m}(M\omega,\chi)
e^{i {c_{\ell m} \over M\omega}}
e^{i(\phi_c+\omega t_c)}\,,
\end{equation}
where $(A_{\ell m},p_{\ell m},c_{\ell m})$ are phenomenological parameters describing the source-dependent amplitude and phase, while $\phi_c$ and $t_c$ are the reference phase and time, respectively. Reference~\cite{Rosato:2026apq} applied this model to the $(2,2)$ multipole in real gravitational-wave data and proposed a test of GR based on its consistency with independent time-domain QNM analyses.

The model can be extended to include several multipoles. If higher multipoles are resolved in the data, two applications become possible. First, Bayesian model comparison between models with and without additional multipoles quantifies the evidence for their presence in the signal. Second, treating the multipoles independently provides a consistency test of GR, by comparing the remnant mass $M$ and spin $\chi$ inferred from each of them. In the following, we apply both approaches to GW250114 to investigate the possible presence of the $(4,4)$ multipole in the signal.
\subsection{$(2,2)+(4,4)$ analysis of GW250114}

The presence of the $(4,4)$ multipole in GW250114 has been investigated by the LVK Collaboration~\cite{LIGOScientific:2025wao}, finding a mild preference for its inclusion with a Bayes factor of $\log_{10}\mathcal{B}=0.54\pm0.18$ from a time-domain post-merger analysis. Here we investigate its presence through a frequency-domain \textsc{GreyRing} analysis. We compare a model containing only the dominant $(2,2)$ multipole with one including both the $(2,2)$ and $(4,4)$ contributions, assuming a common remnant mass and spin. The two multipoles have independent phenomenological parameters $(A_{\ell m},p_{\ell m},c_{\ell m})$ and we compare the two hypotheses through the Bayes factor
\begin{equation}
\mathcal{B}^{22+44}_{22}=\frac{\mathcal{Z}_{22+44}}{\mathcal{Z}_{22}}\,,
\end{equation}
where 
\begin{equation}
    \mathcal{Z}_H=\int d\boldsymbol{\theta}\,\mathcal{L}(d|\boldsymbol{\theta},H)\pi(\boldsymbol{\theta}|H)
\end{equation}
is the Bayesian evidence for hypothesis $H$, obtained by marginalizing the likelihood over the model parameters $\boldsymbol{\theta}$ with prior distribution $\pi$.

The $(2,2)+(4,4)$ model reads
\begin{equation}
\tilde h(\omega)=\sum_{\ell=2,4}\sum_{m=\pm\ell}{}_{-2}Y_{\ell m}(\iota,\varphi)\tilde h_{\ell m}(\omega)\,,
\end{equation}
where $\iota$ is the inclination angle, $\varphi$ the azimuthal angle of the observer in the source frame, and ${}_{-2}Y_{\ell m}$ are the spin-weighted \emph{spherical} harmonics.

\begin{figure}[t]
    \centering
    \includegraphics[width=\columnwidth]{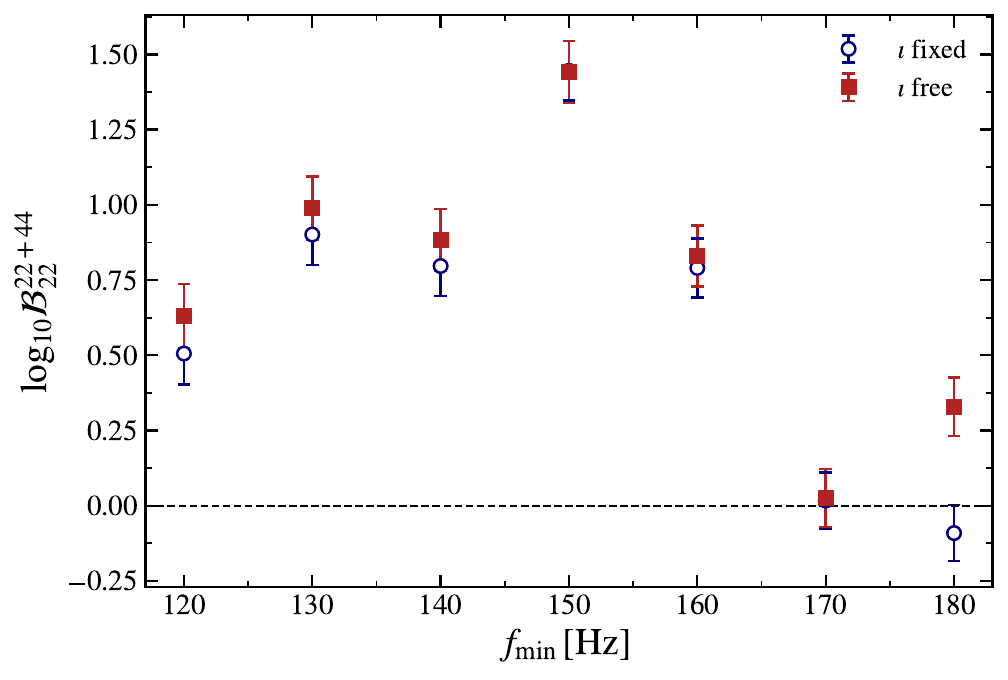}
    \caption{Bayes factor between the $(2,2)+(4,4)$ and $(2,2)$-only models for GW250114 as a function of the lower frequency cutoff $f_{\min}$. Open circles refer to the analysis with the inclination fixed to the value adopted in Ref.~\cite{Rosato:2026apq}, filled squares to the analysis in which the inclination is sampled. Error bars indicate the numerical uncertainties of the Bayesian evidences, and the dashed line marks equal evidence for the two models.
    }
    \label{fig:bayes_factor}
\end{figure}

For $f_{\min}\in [120,160]\,\mathrm{Hz}$ the data prefer the $(2,2)+(4,4)$ model, with $\log_{10}\mathcal{B}^{22+44}_{22}$ ranging from $\simeq0.5$ to $\simeq1.45$, with the maximum reached at $f_{\min}=150\,\mathrm{Hz}$ (see Fig.~\ref{fig:bayes_factor}). We verified that this value is not a sampler fluctuation by repeating the analysis with different random seeds, which yield consistent results. For $f_{\min}\gtrsim170\,\mathrm{Hz}$ the preference disappears, with $|\log_{10}\mathcal{B}^{22+44}_{22}|\lesssim0.3$. As $f_{\min}$ increases, the signal-to-noise ratio~(SNR) contained in the analyzed band decreases, and the larger prior volume of the $(2,2)+(4,4)$ model penalizes its evidence relative to the $(2,2)$ model. Indeed, the posteriors on the $(4,4)$ parameters broaden significantly for $f_{\min}\gtrsim160\,\mathrm{Hz}$, as discussed in App.~\ref{app:bayesiananalysis}.

Since the $(4,4)$ multipole enters the detected strain through ${}_{-2}Y_{4\pm4}(\iota,\varphi)$, its contribution relative to the dominant multipole depends on the inclination, $|{}_{-2}Y_{4\pm4}/{}_{-2}Y_{2\pm2}|\propto\sin^2\iota$. The Bayes factor can therefore be sensitive to the value of $\iota$, which in our baseline analysis is fixed to the value adopted in Ref.~\cite{Rosato:2026apq}. Injections of numerical-relativity surrogate signals, presented in App.~\ref{app:injections}, show that this sensitivity can be significant. To assess its impact on GW250114, we repeated the analysis sampling $\iota$ in both hypotheses (filled squares in Fig.~\ref{fig:bayes_factor}). For $f_{\min}\leq170\,\mathrm{Hz}$ the two analyses agree within the numerical uncertainties, with the free-inclination analysis yielding slightly larger values, by at most $\simeq0.13$. At $f_{\min}=180\,\mathrm{Hz}$ the two values differ ($\simeq-0.1$ and $\simeq0.3$, respectively), but neither indicates a significant preference for either model. The support for the $(4,4)$ multipole is therefore not an artifact of the fixed inclination.

\subsection{Multimode consistency test}
Including additional multipoles also enables new consistency tests of GR. Since all multipoles originate from the same remnant, they should provide consistent measurements of its mass and spin. We test this by assigning independent remnant parameters, $(M_{22},\chi_{22})$ and $(M_{44},\chi_{44})$, to the $(2,2)$ and $(4,4)$ multipoles, rather than imposing a common mass and spin. Due to the additional parameters, the posteriors are broader than in the analysis with common remnant parameters.

\begin{figure}[h]
    \centering
    \includegraphics[width=0.85\linewidth]{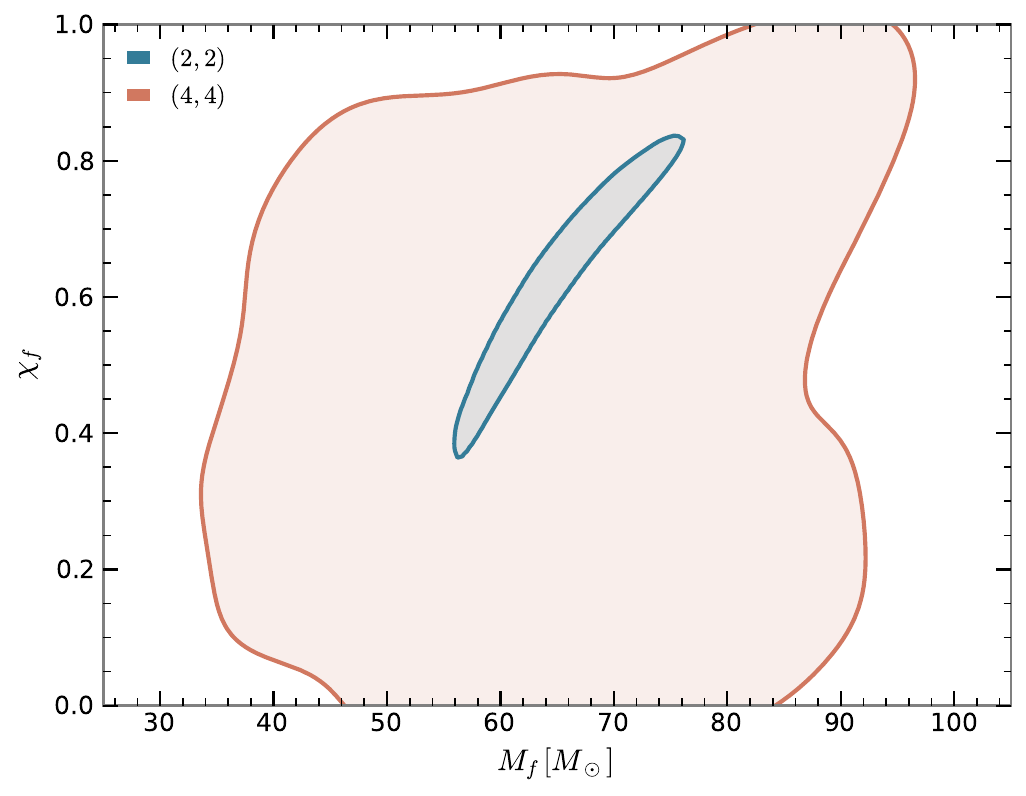}
    \caption{$90\%$ credible regions for the remnant mass and spin inferred independently from the $(2,2)$ and $(4,4)$ multipoles of GW250114, using the frequency range $120$--$600\,\mathrm{Hz}$.}
    \label{fig:2244ind}
\end{figure}

Figure~\ref{fig:2244ind} shows the corresponding $90\%$ credible regions for GW250114, obtained by analyzing the frequency range $120$--$600\,\mathrm{Hz}$ with uniform priors $M_{22},M_{44}\in[20,100]\,M_\odot$. This range is wider than the one adopted for the common remnant mass in Eq.~\eqref{eq:priors}, since the mass inferred from the $(4,4)$ multipole alone is poorly constrained. While the $(2,2)$ multipole still provides relatively tight constraints, the mass and spin inferred from the $(4,4)$ multipole remain poorly determined, although consistent with the $(2,2)$ measurement.

The current measurement of the $(4,4)$ multipole is too weak to provide a stringent consistency test. As higher multipoles become better resolved in future gravitational-wave observations, this approach could provide a more stringent test of GR and of the Kerr nature of the remnant.

\section{Spin-induced spherical-spheroidal mixing}
\label{sec:mixing}

In the previous section we formulated the multimode analysis in terms of spin-weighted spherical harmonics. This approximation is adequate at current detector sensitivity for the $(2,2)$ and $(4,4)$ multipoles considered above, for which spherical-spheroidal mixing is expected to have a negligible impact. However, accurately modeling higher multipoles in general requires accounting for the fact that the angular eigenfunctions of the Teukolsky equation are spin-weighted spheroidal harmonics ${}_sS_{\ell m}(a\omega;\theta,\phi)$, rather than spherical harmonics. The difference between these two bases leads to spherical-spheroidal mode mixing, which can significantly affect the frequency-domain structure of individual multipoles.
Writing
\begin{equation}
{}_sS_{\ell m}(a\omega;\theta,\phi)=S^{(s)}_{\ell m}(a\omega;\theta)e^{im\phi}\,,
\end{equation}
and defining $x=\cos\theta$, the angular function satisfies~\cite{Teukolsky:1973ha,Berti:2014fga}
\begin{equation}
\begin{split}
&\frac{d}{dx}\left[(1-x^2)\frac{dS^{(s)}_{\ell m}}{dx}\right]+\Bigg[(a\omega x)^2-2a\omega s x\\&\quad\quad\quad+s+{}_sA_{\ell m}(a\omega)-\frac{(m+sx)^2}{1-x^2}\Bigg]S^{(s)}_{\ell m}=0\,.
\end{split}
\label{eq:spheroidal_equation}
\end{equation}
In the spherical limit, $a\omega=0$, spheroidal harmonics coincide with spherical harmonics. For $a\omega\neq0$ the two sets differ but, since spherical harmonics form a complete basis, spheroidal harmonics can be expanded in terms of them. Axial symmetry implies that different values of $m$ do not mix~\cite{Berti:2014fga}, so that
\begin{equation}
{}_sS_{\ell m}(a\omega;\theta,\phi)=\sum_{\ell'\geq {\rm max}(|m|,|s|)}^{\infty}\mu^m_{\ell'\ell}(a\omega)\,{}_sY_{\ell'm}(\theta,\phi)\,,
\label{eq:spheroidal_spherical_expansion}
\end{equation}
where the mixing coefficients are defined by
\begin{equation}
\mu^m_{\ell'\ell}(a\omega)=\int d\Omega\,{}_sY^*_{\ell'm}(\theta,\phi)\,{}_sS_{\ell m}(a\omega;\theta,\phi)\,.
\label{eq:mixing_coeff_definition}
\end{equation}
Spin-induced spherical-spheroidal mixing therefore acts only among different $\ell$ within a fixed $m$ sector. Furthermore, $\mu^m_{\ell'\ell}(0)=\delta_{\ell'\ell}$, so that mixing vanishes in the Schwarzschild limit as well as in the zero-frequency limit.

A useful property of the real-frequency problem is that the mixing coefficients are real~\cite{Berti:2014fga}. This differs from the QNM case, where $a\omega=a\omega_{\ell mn}$ is complex and the corresponding mixing coefficients are complex and overtone dependent~\cite{Berti:2014fga}.

Since at fixed $m$ the spherical and spheroidal harmonics form orthonormal bases for real $a\omega$, the mixing matrix $[\boldsymbol{\mu}_m(a\omega)]_{\ell'\ell}=\mu^m_{\ell'\ell}(a\omega)$ is real and orthogonal, $\boldsymbol{\mu}_m^{-1}(a\omega)=\boldsymbol{\mu}_m^T(a\omega)$. Therefore, while the Kerr reflection operator is diagonal in the spheroidal basis,
\begin{equation}
\mathbf R^{(S)}_m(\omega)={\rm diag}\left[R_{\ell m}(M\omega,\chi)\right],
\label{eq:spheroidal_reflection_matrix}
\end{equation}
in the spherical basis it reads
\begin{equation}
\mathbf R^{(Y)}_m(\omega)=\boldsymbol{\mu}_m(a\omega)\mathbf R^{(S)}_m(\omega)\boldsymbol{\mu}_m^T(a\omega).
\label{eq:spherical_reflection_matrix}
\end{equation}
Thus, spherical-spheroidal mixing makes the scattering problem nondiagonal in $\ell$ at fixed $m$.

\subsection{Magnitude of the mixing coefficients}
\label{sec:mixing_magnitude}

The spherical-spheroidal mixing coefficients decrease rapidly as the angular separation $|\ell'-\ell|$ increases, as can be understood from perturbation theory around the spherical limit~\cite{Berti:2014fga}. For gravitational perturbations, the leading-order correction in $a\omega$ couples neighboring multipoles, giving the following scaling for the off-diagonal mixing coefficients in the small-$|a\omega|$ limit
\begin{equation}
|\mu^m_{\ell'\ell}(a\omega)|=\mathcal{O}\left(|a\omega|^{|\ell'-\ell|}\right),\qquad \ell'\neq\ell\,.
\label{eq:mixing_scaling}
\end{equation}
At small $|a\omega|$, the dominant correction comes from $\ell'=\ell\pm1$ and contributions with larger $|\ell'-\ell|$ are progressively suppressed. This hierarchy persists also beyond the perturbative regime~\cite{Berti:2014fga}.

\begin{figure}[t]
\centering
\includegraphics[width=\columnwidth]{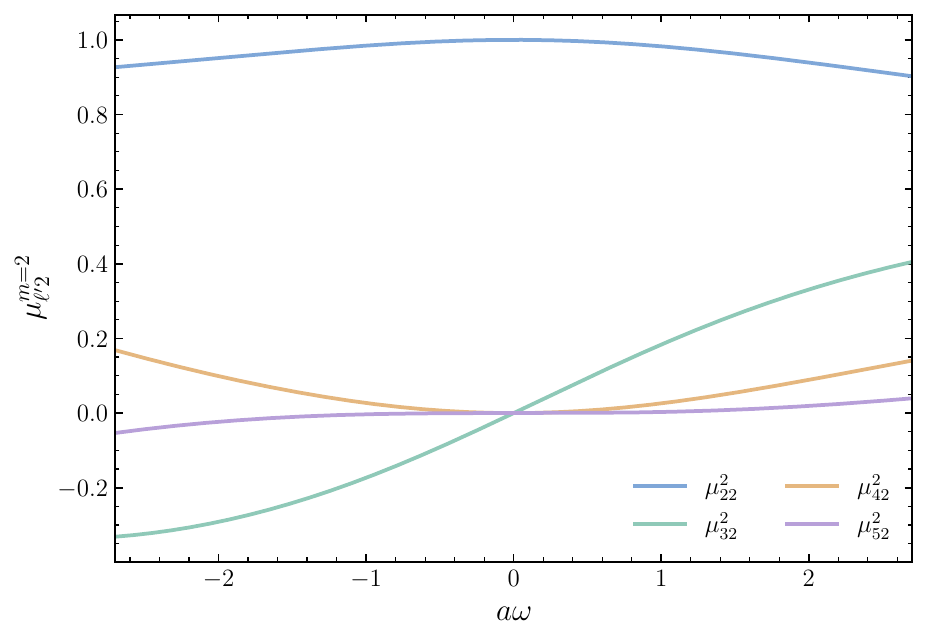}
\caption{Spherical-spheroidal mixing coefficients $\mu^2_{\ell'2}$ ($\ell'=2,3,4,5$) for the spheroidal $(\ell,m)=(2,2)$ mode as functions of the dimensionless angular coupling $a\omega$. The spherical limit is recovered at $a\omega=0$, where $\mu^2_{22}=1$ and the off-diagonal coefficients vanish. Increasing $|a\omega|=|\chi M\omega|$ enhances the mixing, while coefficients with larger $|\ell'-\ell|$ remain progressively suppressed.}
\label{fig:mixing_22}
\end{figure}

The mixing coefficients depend on the single dimensionless parameter $a\omega=\chi M\omega$, so that mixing increases with both spin and frequency magnitude. As shown in Fig.~\ref{fig:mixing_22} for the spheroidal $(\ell,m)=(2,2)$ mode, the diagonal coefficient $\mu^2_{22}$ remains close to unity over a broad frequency range, while the largest off-diagonal contribution comes from $\ell'=3$. For $a\omega\simeq1$, a value reached within the ringdown band of rapidly spinning remnants, $|\mu^2_{32}|\approx0.2$, whereas the $\ell'=4$ and $\ell'=5$ contributions remain at the percent level or below.

The importance of spherical-spheroidal mixing also depends on the relative excitation amplitudes of the spheroidal modes. Consider, for instance, the standard QNM description of quasicircular, nonprecessing, comparable-mass mergers, where the $(2,2)$ mode typically dominates the linear ringdown and the $(3,2)$ mode is much less excited~\cite{Cheung:2023vki}. The contribution of the spheroidal $(3,2)$ mode to the spherical $(2,2)$ multipole is thus suppressed by both its small excitation amplitude and the mixing coefficient. Conversely, even a small mixing coefficient can lead to a sizable contribution of the dominant $(2,2)$ mode to the spherical $(3,2)$ multipole.

For fundamental QNMs this hierarchy is not typically altered dramatically during the relevant portion of the ringdown, since fundamental modes have comparable damping rates for similar values of $\ell$~\cite{Berti:2009kk}. Schematically, the relative contribution of a spheroidal mode $(\ell,m)$ to the spherical $(\ell',m)$ QNM signal is
\begin{equation}
\mathcal C^{\rm QNM}_{\ell'\ell}(t)=\left|\frac{\mu^m_{\ell'\ell}A_{\ell m}}{\mu^m_{\ell'\ell'}A_{\ell' m}}\right|e^{[\mathrm{Im}(\omega_{\ell m0})-\mathrm{Im}(\omega_{\ell' m0})]t}\,,
\label{eq:qnm_contamination}
\end{equation}
so that the relative excitation amplitudes and the angular mixing coefficients largely determine which spherical multipoles are significantly affected.

For the real-frequency \textsc{GreyRing} model, the frequency dependence introduces an additional ingredient. In the spheroidal basis, the spectral amplitude of each mode can be written schematically as~\cite{Rosato:2025ulx}
\begin{equation}
|\tilde h^{(S)}_{\ell m}(\omega)|=\mathcal A_{\ell m}(\omega)\left|R_{\ell m}(M\omega,\chi)\right|\,,
\label{eq:GreyRing_spheroidal_amplitude}
\end{equation}
where $\mathcal A_{\ell m}(\omega)$ contains the source-dependent amplitude and the smooth power-law dependence of the \textsc{GreyRing} model. The relative contamination of a spherical multipole therefore becomes
\begin{equation}
\mathcal C_{\ell'\ell}(\omega)=\left|\frac{\mu^m_{\ell'\ell}(a\omega)}{\mu^m_{\ell'\ell'}(a\omega)}\right|\frac{\mathcal A_{\ell m}(\omega)}{\mathcal A_{\ell' m}(\omega)}\left|\frac{R_{\ell m}(M\omega,\chi)}{R_{\ell' m}(M\omega,\chi)}\right|\,.
\label{eq:GreyRing_contamination}
\end{equation}
As in the QNM case, the source-amplitude hierarchy remains a central factor in determining the relevance of the mixed contributions. Modes that are more strongly excited are more likely to leave a visible imprint on spherical multipoles with the same $m$, whereas contamination from intrinsically weaker modes remains suppressed.

In the real-frequency description, mode mixing also depends on the ratio of reflectivities in Eq.~\eqref{eq:GreyRing_contamination}. The Kerr reflectivity decays approximately exponentially above a characteristic frequency close to the real part of the fundamental QNM frequency. Since this frequency generally increases with $\ell$, higher-$\ell$ reflectivities remain sizable up to higher frequencies. Thus, for $\ell>\ell'$, there can be a frequency interval in which
\begin{equation}   \label{eq:enhancementR}
\left|R_{\ell m}/R_{\ell' m}\right|>1\,.
\end{equation}
This frequency-dependent factor does not by itself determine the relevance of mode mixing, which remains the result of the combined hierarchy of mixing coefficients, source amplitudes, and reflectivities. It can nevertheless enhance the relative contribution of a higher-\(\ell\) mode in selected frequency ranges, partially compensating for its smaller angular coupling or intrinsic excitation. This enhancement is specific to the real-frequency scattering description.

\subsection{Impact on NR waveform modeling}
We focus on quasicircular, nonprecessing, comparable-mass binaries. Two regimes are especially relevant for mode mixing:
\begin{itemize}
\item \textit{Amplitude-driven mixing.} Even a small mixing coefficient can significantly affect a subdominant spherical multipole if it couples to a strongly excited spheroidal mode. This is the case, for instance, of the spherical $(3,2)$ multipole, which receives a contribution from the dominant spheroidal $(2,2)$ mode.

\item \textit{Reflectivity-enhanced mixing at high spin.} At large remnant spins, mixing can also significantly affect the dominant spherical multipole. Besides the increase in the mixing coefficients with $a\omega$, the slower decay of higher-$\ell$ reflectivities can compensate for the smaller excitation amplitudes of the subdominant modes, enhancing their relative contribution at high frequencies.
\end{itemize}
We illustrate both regimes with NR waveforms from the SXS catalog~\cite{Scheel:2025jct}.

\subsubsection{Mixing driven by the amplitude hierarchy}

We consider the equal-mass, nonspinning simulation \texttt{SXS:BBH:3617}, with $q=1$ and $\chi_1=\chi_2=0$, whose remnant has dimensionless spin $\chi\simeq 0.69$, focusing on the spherical $(3,2)$ multipole.
For this configuration, the spheroidal $(2,2)$ mode is substantially more strongly excited than the intrinsic $(3,2)$ contribution.
As a result, the leakage of the $(2,2)$ mode into the spherical $(3,2)$ multipole can become visible despite the relatively small value of the corresponding mixing coefficient.

\begin{figure}[ht]
\centering
\includegraphics[width=\columnwidth]{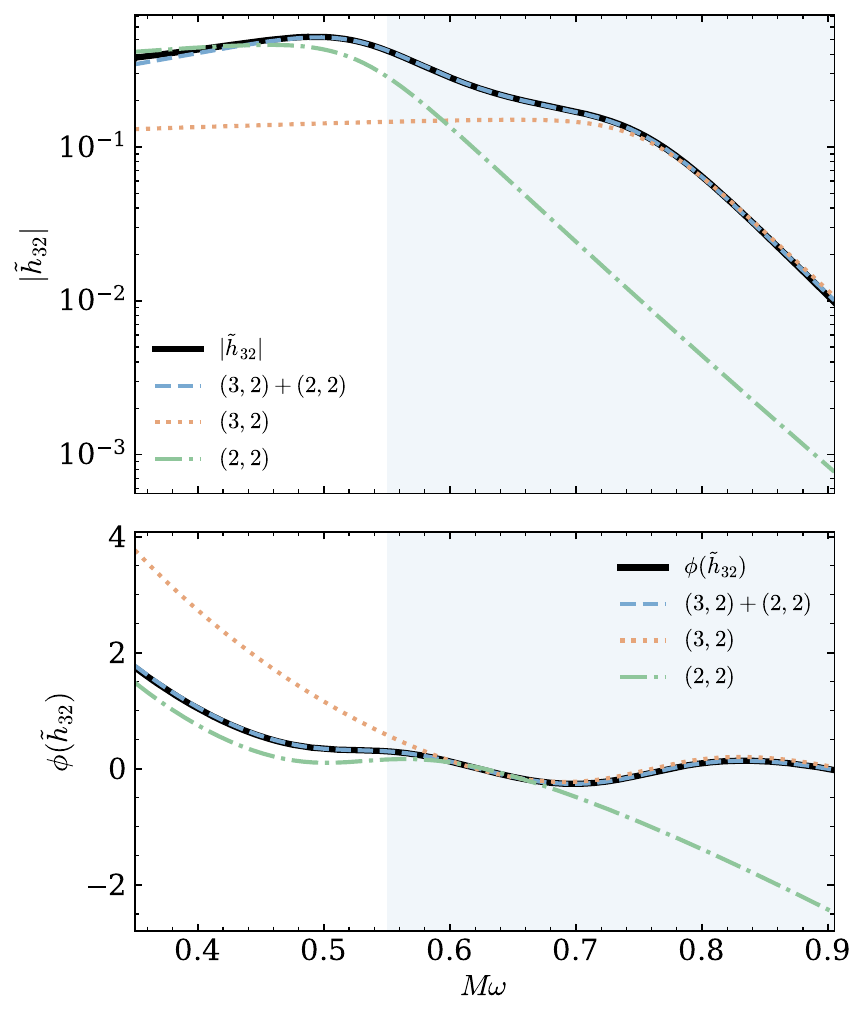}
\caption{Amplitude (top) and phase (bottom) of the frequency-domain spherical $(3,2)$ multipole of \texttt{SXS:BBH:3617} and its decomposition in the \textsc{GreyRing} model including spherical-spheroidal mixing.
The black solid curve is the NR waveform and the orange dotted curve is the intrinsic spheroidal $(3,2)$ contribution.
The green dash-dotted curve is the contribution induced by mixing with the dominant spheroidal $(2,2)$ mode, whose \textsc{GreyRing} parameters are fixed by an independent fit of the $(2,2)$ multipole.
The light-blue dashed curve is the total model, Eq.~\eqref{eq:mixing_32_model}, and the shaded region marks the fitting interval.
The best-fit parameters are $A_{32}=0.177$, $p_{32}=-0.246$, and $c_{32}=1.44$, yielding a mismatch $\mathcal{M}\simeq4.2\times 10^{-6}$, whereas neglecting mode mixing yields $\mathcal{M}\simeq1.8\times 10^{-2}$.}
\label{fig:mixing_32}
\end{figure}

The mixing is already visible in the frequency-domain NR waveform.
As shown in Fig.~\ref{fig:mixing_32}, the spectrum of the spherical $(3,2)$ multipole (black solid curve) has a qualitatively different structure from the simpler spectrum of the dominant $(2,2)$ mode; see, e.g., Fig.~1 of Ref.~\cite{Rosato:2026apq}.
The $(3,2)$ spectrum shows two distinct knees, rather than a single one, before the exponential decay at high frequencies.
The lower- and higher-frequency knees are associated with the spheroidal $(2,2)$ and $(3,2)$ modes, respectively.

The decomposition in Fig.~\ref{fig:mixing_32} reproduces the NR spectrum quantitatively.
The intrinsic spheroidal $(3,2)$ contribution (orange dotted curve) reproduces the numerical waveform at high frequencies, approximately for $M\omega\gtrsim 0.7$, but fails to capture the additional structure at lower frequencies.
We therefore model the spherical multipole as
\begin{equation}
\begin{split}
&\frac{\tilde{h}_{32}}{M e^{i(\phi_c+\omega t_c)}}
=\mu^{2}_{33}(\chi M \omega)\frac{A_{32} e^{i c_{32}/(M\omega)}}{(M\omega)^{p_{32}}}
R_{32}(M\omega,\chi)\\&\quad \quad\quad+
\mu^{2}_{32}(\chi M\omega)
\frac{A_{22} e^{i c_{22}/(M\omega)}}{(M\omega)^{p_{22}}}
R_{22}(M\omega,\chi)\, .
\end{split}
\label{eq:mixing_32_model}
\end{equation}
We treat the $(3,2)$ mode as a perturbation of the dominant one. The parameters $A_{22}$, $p_{22}$, and $c_{22}$ are fixed by an independent fit of the spherical $(2,2)$ multipole, which at this order coincides with the spheroidal $(2,2)$ mode, since $\mu^2_{22}\simeq1$ and the contribution of the spheroidal $(3,2)$ mode on the spherical $(2,2)$ multipole is doubly suppressed, by the small coefficient $\mu^2_{23}$ and by $A_{32}\ll A_{22}$. The fit of the dominant multipole is therefore unaffected by the inclusion of mixing in the subdominant one. The mixing coefficient $\mu^{2}_{32}(\chi M\omega)$ is fully determined by the remnant mass and spin, so that including spherical-spheroidal mixing introduces \emph{no additional free parameters}: the only parameters varied in the fit are $A_{32}$, $p_{32}$, and $c_{32}$, as in the original \textsc{GreyRing} model without mixing.

The mixed $(2,2)$ contribution is shown separately by the green dash-dotted curve in Fig.~\ref{fig:mixing_32}. Once this contribution is included, the model also reproduces the low-frequency structure of the spherical $(3,2)$ spectrum, and the total model (light-blue dashed curve) is visually indistinguishable from the NR waveform in both amplitude and phase.
We perform the fit over the same frequency region used in the standard \textsc{GreyRing} analysis of the individual multipoles, following the prescription described in the Supplemental Material of Ref.~\cite{Rosato:2026apq}.
The resulting mismatch, defined as in Ref.~\cite{Rosato:2026apq}, is $\mathcal{M}\simeq4.2\times 10^{-6}$, compared with $\mathcal{M}\simeq1.8\times10^{-2}$ when mode mixing is neglected. 

\begin{figure}
    \centering
    \includegraphics[width=\linewidth]{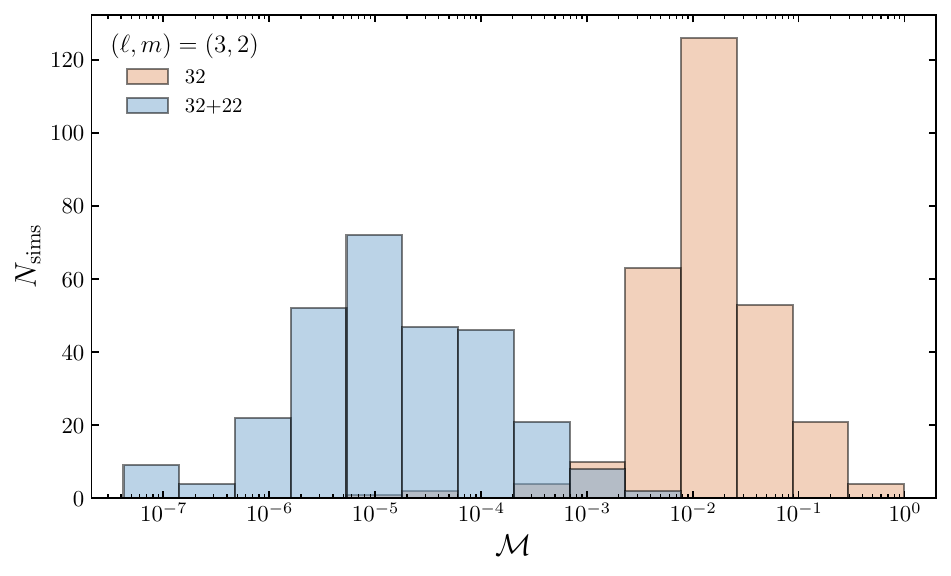}\\
    \includegraphics[width=\linewidth]{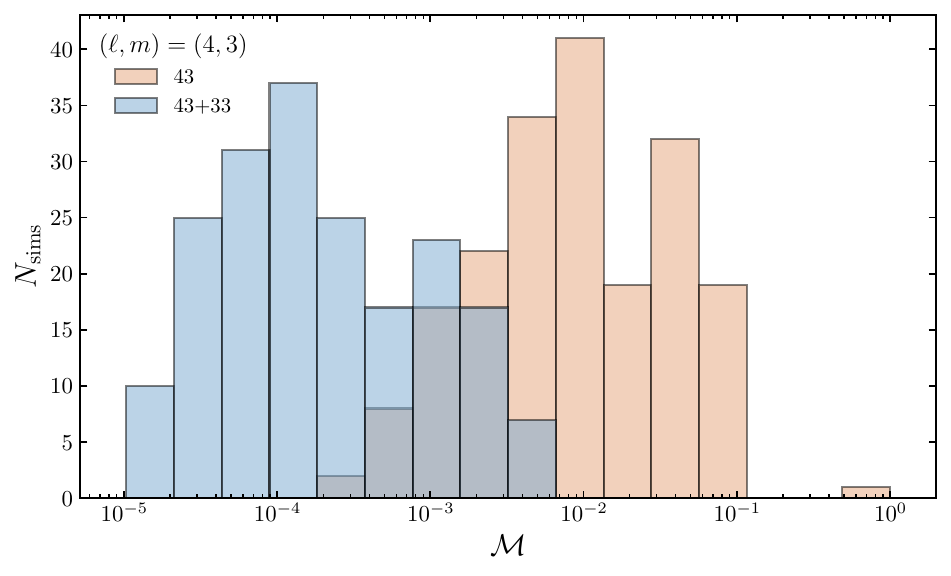}
    \caption{Mismatch distributions for the spherical $(3,2)$ (top panel) and $(4,3)$ (bottom panel) multipoles across quasicircular, nonprecessing, aligned-spin NR simulations with \texttt{SXS} ID $\geq 1000$ (285 simulations for the $(3,2)$ multipole, and 195 with $q>1.001$ for the $(4,3)$ multipole). Orange: without mode mixing; blue: including the contribution of the parent spheroidal mode ($(2,2)$ and $(3,3)$, respectively). Without spherical-spheroidal mixing, typical mismatches are of order $10^{-2}$ for both multipoles. Including the predicted mode-mixing contributions reduces them to $\sim 10^{-5}$ for $(3,2)$ and $\sim 10^{-4}$ for $(4,3)$.}
    \label{fig:sims}
\end{figure}

We further test this framework on 285 quasicircular, nonprecessing, aligned-spin NR simulations with \texttt{SXS} ID $\geq 1000$, focusing on the spherical $(3,2)$ and $(4,3)$ multipoles\footnote{For the $(4,3)$ multipole we only consider 195 simulations with mass ratio $q>1.001$, since the $(3,3)$ mode is strongly suppressed for nearly equal-mass binaries.}. In both cases, the mixing contribution is computed from the dominant spheroidal mode with the same $m$, namely $(2,2)$ for the spherical $(3,2)$ multipole and $(3,3)$ for the spherical $(4,3)$ multipole, with parameters fixed by independent fits. Figure~\ref{fig:sims} shows that neglecting spherical-spheroidal mixing typically leads to mismatches of order $10^{-2}$, while including the known mixing contribution reduces them to $\sim 10^{-5}$ for $(3,2)$ and $\sim 10^{-4}$ for $(4,3)$. The resulting mismatches are also smaller than those typically achieved by QNM-based models~\cite{Crescimbeni:2025ytx}.

\subsubsection{Reflectivity-enhanced mixing at high spin}

We next consider a highly spinning remnant to illustrate how reflectivity-enhanced mixing can affect even the dominant spherical $(2,2)$ multipole, which is generally expected to be only weakly contaminated by other spheroidal modes. We consider \texttt{SXS:BBH:4123}, whose remnant has spin $\chi\simeq0.915$.

The spherical $(2,2)$ waveform can be decomposed schematically as
\begin{equation}
\tilde h^{(Y)}_{22}=\mu^{2}_{22}\tilde h^{(S)}_{22}+\mu^{2}_{23}\tilde h^{(S)}_{32}+\mu^{2}_{24}\tilde h^{(S)}_{42}+\cdots .
\label{eq:highspin_mixing}
\end{equation}
The mixing coefficients $\mu^{2}_{2\ell}$ are fixed by the angular eigenfunctions, while each spheroidal component is described by the corresponding \textsc{GreyRing} model, Eq.~\eqref{eq:fullmodel}, with its own phenomenological parameters $(A_{\ell 2},p_{\ell 2},c_{\ell 2})$.

\begin{figure}[t]
\centering
\includegraphics[width=\columnwidth]{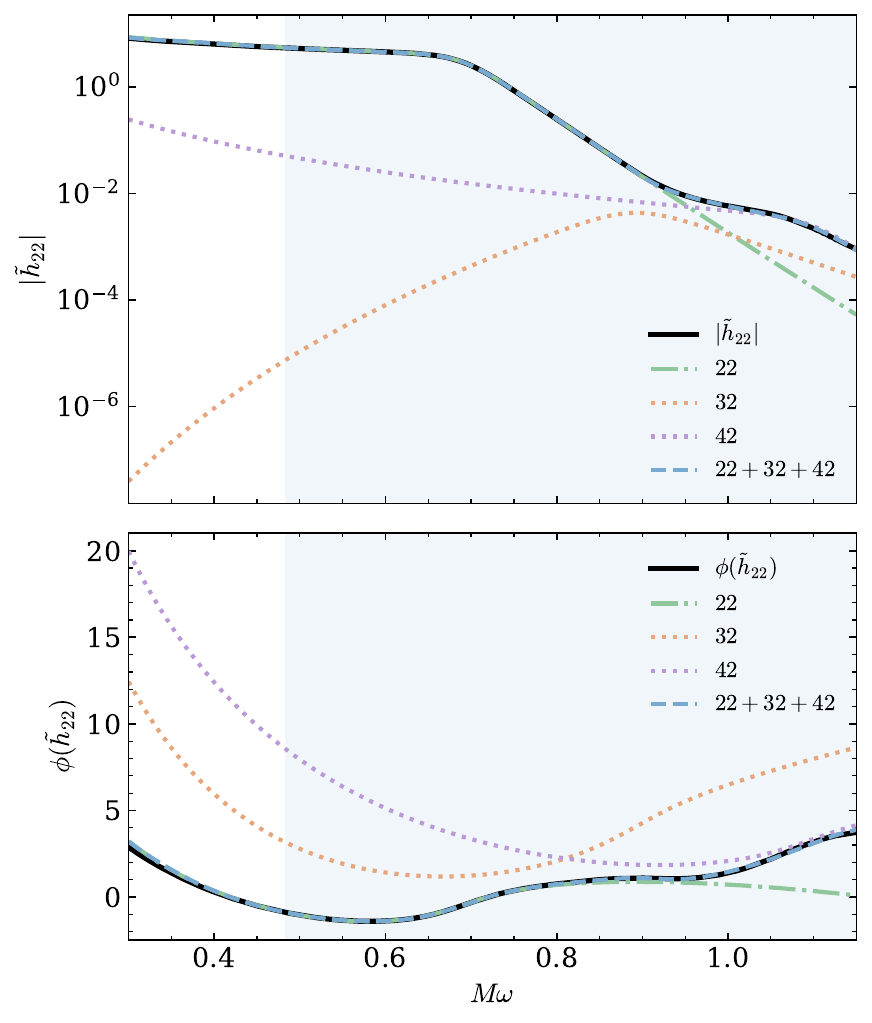}
\caption{
Amplitude (top) and phase (bottom) of the spherical $(2,2)$ multipole of \texttt{SXS:BBH:4123}, with remnant spin $\chi\simeq0.915$. The black curve is the NR waveform, while the colored curves denote the individual spheroidal $(2,2)$ (green dash-dotted), $(3,2)$ (orange dotted), and $(4,2)$ (purple dotted) contributions. The total model, $22+32+42$ (light-blue dashed), is nearly indistinguishable from the NR waveform over the fitting interval (shaded region). The $(2,2)$ component dominates at low frequency but is strongly suppressed beyond its characteristic turnover, where the $(4,2)$ contribution becomes important and produces the visible high-frequency structure in both amplitude and phase, while the $(3,2)$ contribution remains subdominant. The full model yields $\mathcal{M}_{22+32+42}\simeq 8.3\times10^{-7}$, whereas neglecting mode mixing yields $\mathcal{M}\simeq3.9\times 10^{-5}$.}
\label{fig:highspin_22}
\end{figure}

Figure~\ref{fig:highspin_22} shows the resulting decomposition. At low and intermediate frequencies, the signal is almost entirely controlled by the spheroidal $(2,2)$ component (green dash-dotted curve). Around the onset of its high-frequency suppression, however, the relative importance of the mixed terms increases rapidly. In particular, the $(4,2)$ contribution becomes appreciable for frequencies $M\omega \gtrsim 0.95$.

The fitted amplitudes are $A_{22}\simeq4.03$, $A_{32}\simeq4.22\times10^{-2}$, and $A_{42}\simeq0.343$. The $(3,2)$ mode is weakly excited and plays a minor role in the reconstruction, whereas the $(4,2)$ mode, with $A_{42}\simeq0.085\,A_{22}$, becomes relevant once the $(2,2)$ reflectivity is exponentially suppressed.

The coherent sum of the three spheroidal components (light-blue dashed curve) accurately reproduces the NR waveform throughout the fitting interval, including its high-frequency structure. The resulting mismatch is $\mathcal{M}_{22+32+42}\simeq8.3\times10^{-7}$, about a factor of $50$ smaller than the value $\mathcal{M}\simeq3.9\times10^{-5}$ obtained when neglecting mode mixing.

This example shows that even the dominant spherical multipole can be significantly affected by mixing with subdominant spheroidal modes at high spin.

\section{Conclusions}
\label{sec:conclusions}

In this work, we have extended the \textsc{GreyRing} description of the ringdown to simultaneously model multiple angular channels.

Our frequency-domain analysis of GW250114 favors the inclusion of the $(4,4)$ multipole for lower frequency cutoffs $f_{\min}\in[120,160]\,\mathrm{Hz}$, with $\log_{10}\mathcal{B}^{22+44}_{22}$ ranging from $\simeq0.5$ to $\simeq1.45$, the maximum being reached at $f_{\min}=150\,\mathrm{Hz}$. These values are comparable to or larger than that reported by the LVK Collaboration using time-domain QNM analyses~\cite{LIGOScientific:2025wao}, although the different models make a direct comparison nontrivial. While injections of \texttt{NRSur7dq4} signals show that the Bayes factor is sensitive to the inclination, the preference for the $(4,4)$ multipole in GW250114 persists when the inclination is sampled rather than fixed. Including the $(4,4)$ multipole does not significantly affect the reconstruction of the dominant mode. By allowing for independent remnant parameters in the two multipoles, we find that the mass and spin inferred from the $(4,4)$ multipole, even if poorly constrained, are consistent with those inferred from the $(2,2)$ multipole.

We have also investigated spherical-spheroidal mixing in the real-frequency description of the ringdown. At real frequencies, the mixing matrix is real and orthogonal, and its entries are fully determined by the remnant mass and spin. This allows us to account for the contribution of the dominant spheroidal modes to subdominant spherical multipoles within \textsc{GreyRing} without introducing additional free parameters in their fits. Our analysis of $285$ aligned-spin NR simulations shows that including mode mixing reduces the typical mismatch of the spherical $(3,2)$ and $(4,3)$ multipoles from ${\cal O}(10^{-2})$ to ${\cal O}(10^{-5})$ and ${\cal O}(10^{-4})$, respectively. These values are generally smaller than those reported for QNM-based models~\cite{Crescimbeni:2025ytx}, although the two approaches are not directly comparable. In particular, the leakage of the dominant spheroidal $(2,2)$ mode accounts for the two-knee structure of the spherical $(3,2)$ spectrum.

For rapidly spinning remnants, mixing with higher-$\ell$ spheroidal modes can also modify the high-frequency spectrum of the dominant spherical multipole, due to the slower suppression of their reflectivities.

Including spherical-spheroidal mixing in gravitational-wave data analyses will allow us to model further multipoles, such as $(3,2)$ and $(4,3)$. Since the mixing coefficients depend on the remnant spin, modeling several multipoles may also improve the reconstruction of the remnant properties. It would be interesting to investigate the impact of reflectivity-enhanced mixing on tests of GR with rapidly spinning remnants and to extend our model to precessing and eccentric binaries. As gravitational-wave detectors become more sensitive, measuring the reflectivity of the remnant across different angular channels will provide new opportunities to test its Kerr nature.

\begin{acknowledgments}
R.F.R. thanks the Niels Bohr Institute for its hospitality during the final stages of this work. We acknowledge financial support from the MUR FIS2 Advanced Grant ET-NOW (CUP:~B53C25001080001) and from the INFN TEONGRAV initiative. Numerical computations were partly performed on the Vera and CHRONOS clusters, supported by the Italian Ministry of University and Research (MUR) and by Sapienza University of Rome.
\end{acknowledgments}
\noindent
{\bf \em  Code Availability.}
The \textsc{GreyRing} code is publicly available at
\href{https://github.com/romeofelicerosato-prog/GreyRing}{GreyRing}.

\appendix
\section{Details of the Bayesian analysis}\label{app:bayesiananalysis}
The $(2,2)+(4,4)$ analysis with \textsc{GreyRing} is a straightforward extension of the $(2,2)$ analysis presented in Ref.~\cite{Rosato:2026apq}.
In particular, the $(2,2)+(4,4)$ model is constructed by adding the $(4,\pm4)$ contribution to the detector-frame polarizations, following the same multipolar decomposition described in Appendix B of Ref.~\cite{Rosato:2026apq}. The two multipoles share the same remnant mass $M_f$ and dimensionless spin $\chi_f$, while their phenomenological parameters $(A_{\ell m},p_{\ell m},c_{\ell m})$ are sampled independently.

An additional parameter is required to describe the relative phase between the two multipoles. We introduce a constant phase offset $\Delta\phi_{44}$ for the $(4,4)$ contribution, in addition to the frequency-dependent phase already included in \textsc{GreyRing}. This parameter is necessary because the relative phase is not fixed by the greybody factors alone. We do not introduce an independent time shift for the $(4,4)$ multipole since both contributions share the same reference time, and their relative frequency-dependent phase is determined by the corresponding complex reflection amplitudes.

We perform Bayesian parameter estimation with \texttt{bilby}~\cite{Ashton:2018jfp}, using the \texttt{dynesty} nested sampler~\cite{Speagle:2019ivv} with 1000 live points and a stopping criterion $\Delta\ln\mathcal{Z} = 0.1$. We follow the data-analysis procedure described in Appendix D of Ref.~\cite{Rosato:2026apq}, using the publicly available strain~\cite{LIGOScientific:2019lzm} from the LIGO Hanford and Livingston detectors, sampled at $4096\,\mathrm{Hz}$. The detector response is computed from the two waveform polarizations using the standard antenna pattern functions. The source extrinsic parameters are fixed to the same values adopted in the original \textsc{GreyRing} analysis of Ref.~\cite{Rosato:2026apq}, except in the free-inclination analysis shown in Fig.~\ref{fig:bayes_factor}, in which $\iota$ is sampled with a prior uniform in $\cos\iota \in[-1,1]$. The overall reference-time and phase treatment is kept consistent between the two hypotheses.

The analysis is performed over the frequency interval $f\in[f_{\min},f_{\max}]$, with $f_{\max}=600\,\mathrm{Hz}$ and $f_{\min}$ varied between $120$ and $180\,\mathrm{Hz}$.

We adopt uniform priors on the remnant parameters and on the phenomenological parameters of each multipole:
\begin{align}
&M_f/M_\odot \sim \mathcal{U}(20,85)\,, \quad \chi_f \sim \mathcal{U}(0,0.99)\,, \notag\\
&A_{22} \sim \mathcal{U}(0,50)\,, \quad A_{44} \sim \mathcal{U}(0,5)\,, \notag\\
&p_{22} \sim \mathcal{U}(-3,3)\,, \quad p_{44} \sim \mathcal{U}(-8,8)\,, \label{eq:priors}\\
&c_{22} \sim \mathcal{U}(-10,10)\,, \quad c_{44} \sim \mathcal{U}(-20,20)\,, \notag\\
&\Delta \phi_{44} \sim \mathcal{U}(0,2\pi)\,. \notag
\end{align}
All priors are chosen broad enough to avoid artificial constraints from their boundaries, and we checked that the posteriors are unchanged when the prior ranges are further enlarged. For the multimode consistency test of Fig.~\ref{fig:2244ind}, the common remnant parameters are replaced by $(M_{22},\chi_{22})$ and $(M_{44},\chi_{44})$, with $M_{22}/M_\odot,\,M_{44}/M_\odot\sim\mathcal U(20,100)$, while all other priors are those of Eq.~\eqref{eq:priors}. The wider mass prior accommodates the broad posterior of $M_{44}$, which is poorly constrained by the $(4,4)$ multipole alone.

To quantify the preference for the additional multipole, we compute the Bayes factor between the $22+44$ and $22$ hypotheses from the evidences estimated by the nested sampler.

\begin{figure}[h]  
    \includegraphics[width=0.9\columnwidth]{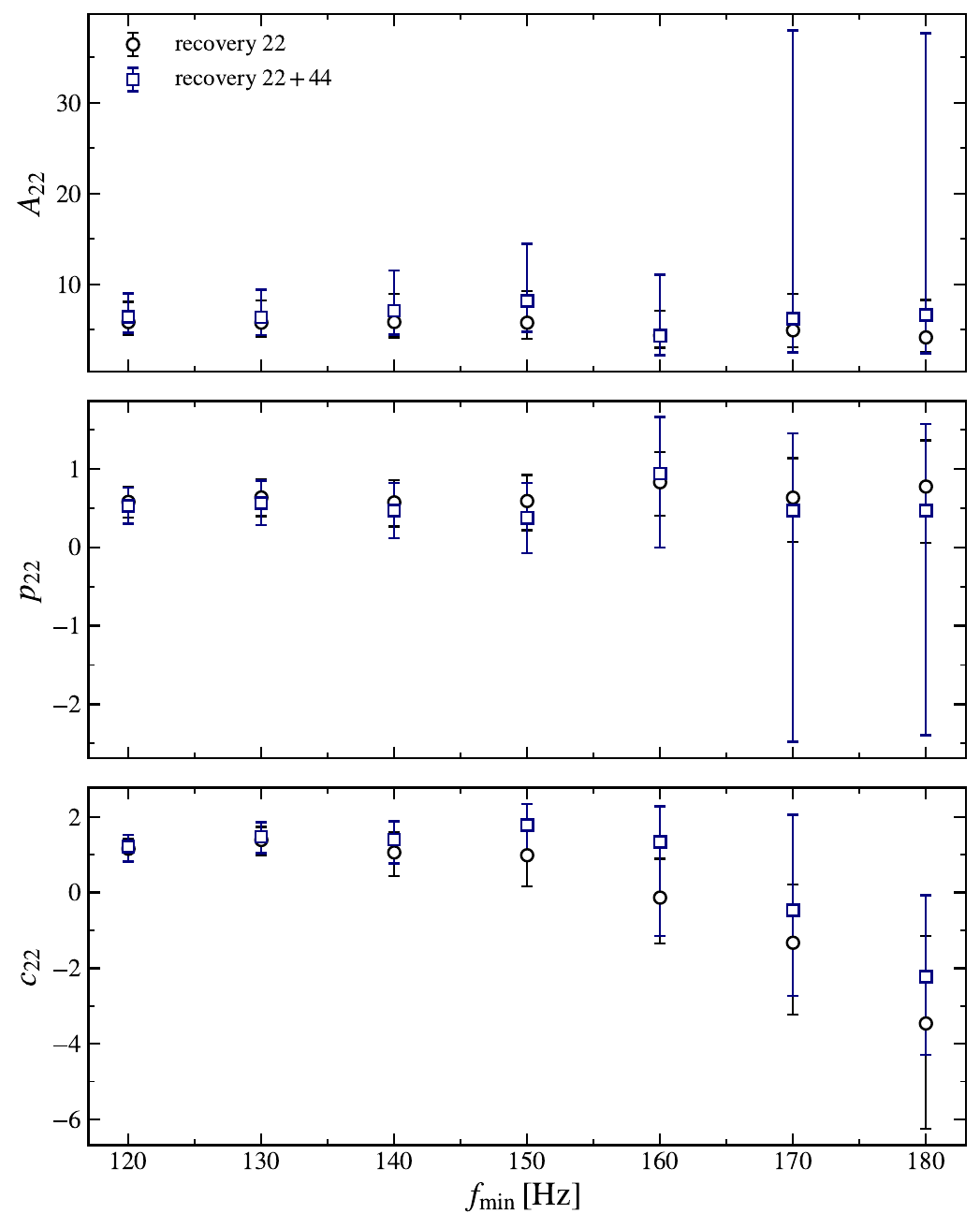}
    \caption{Recovered phenomenological parameters $A_{22}$, $p_{22}$, $c_{22}$ as functions of the lower frequency cutoff $f_{\min}$. Black circles refer to the $22$ hypothesis, while blue squares correspond to the $22+44$ hypothesis. Markers indicate posterior medians and error bars denote the corresponding 90\% credible intervals. The two analyses yield broadly consistent results over the explored frequency range.}
    \label{fig:multimode_22}
\end{figure}

Figure~\ref{fig:multimode_22} compares the recovered phenomenological parameters of the dominant multipole for the two hypotheses. The posterior distributions remain broadly consistent, indicating that the inclusion of the $(4,4)$ contribution does not significantly alter the reconstruction of the dominant mode.

\begin{figure}[h]
    \includegraphics[width=\columnwidth]{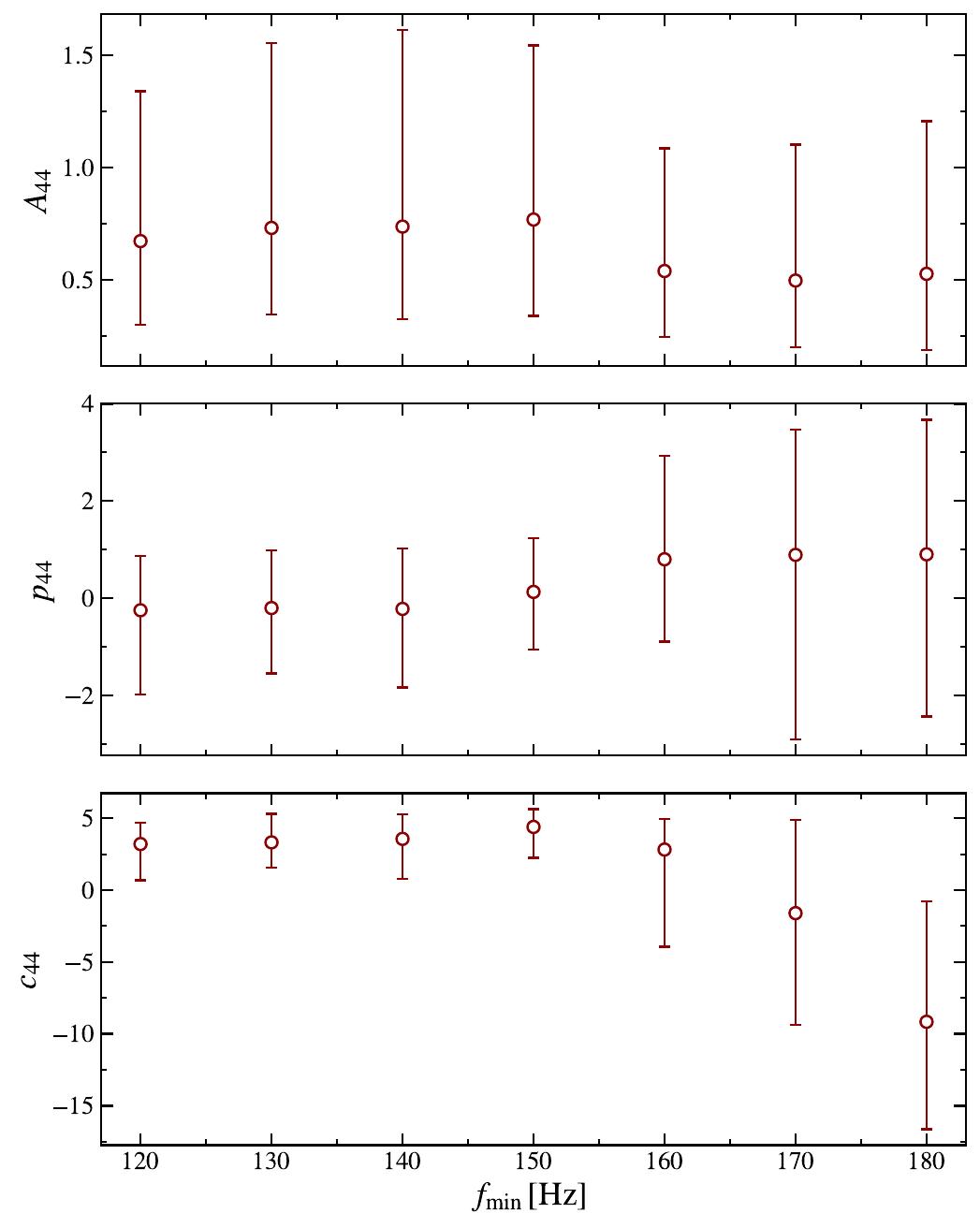}
    \caption{Recovered phenomenological parameters $A_{44}$, $p_{44}$, $c_{44}$ as functions of $f_{\min}$ for the $22+44$ hypothesis. Markers indicate posterior medians and error bars denote the corresponding 90\% credible intervals.
    The constraints become progressively weaker at higher frequency cutoffs, reflecting the reduced sensitivity to the subdominant multipole.}
    \label{fig:multimode_44}
\end{figure}

\begin{figure*}[h]
  \includegraphics[width=0.95\textwidth]{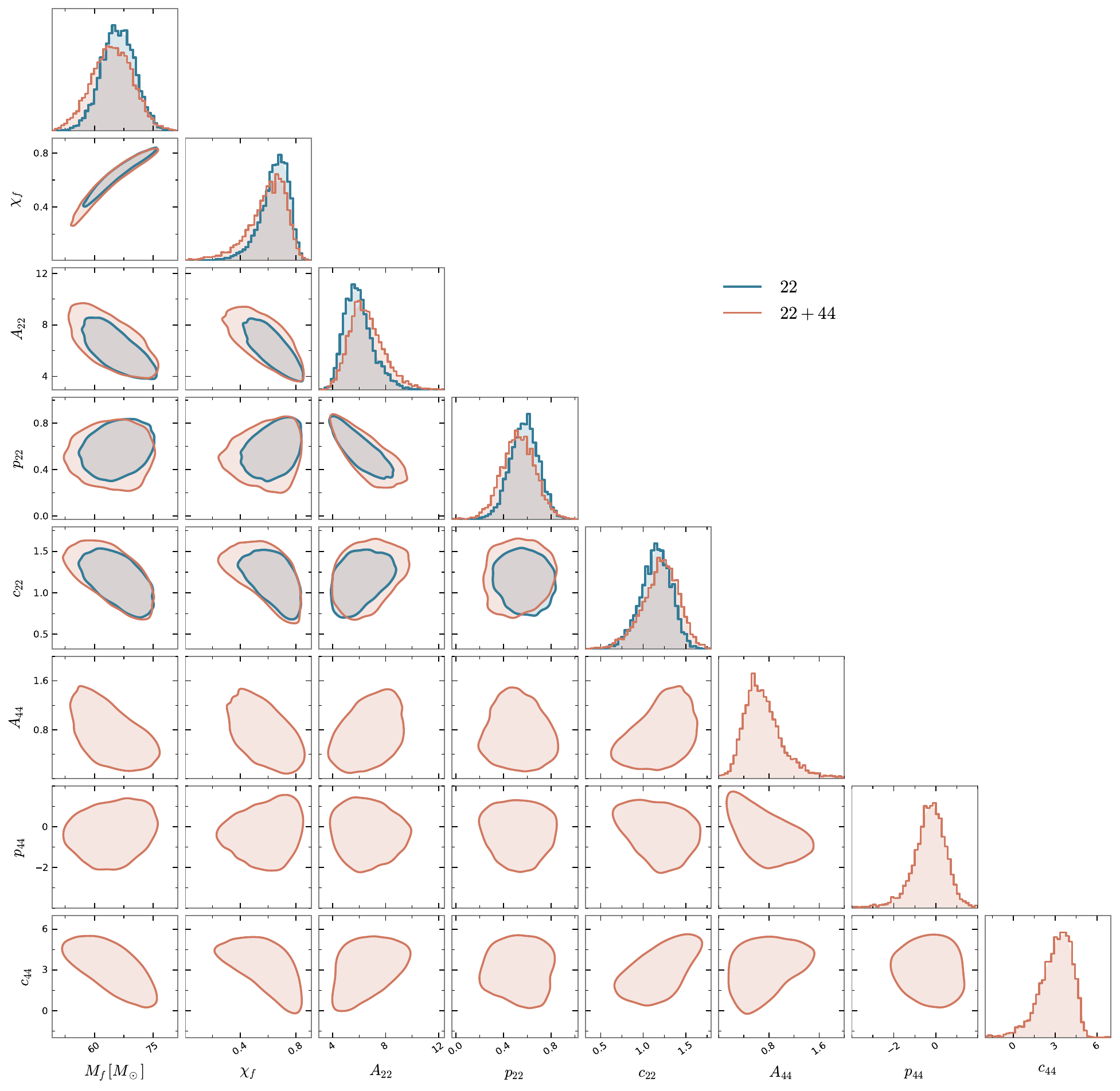}
    \caption{Comparison of the posterior distributions obtained with the $22$ (blue) and $22+44$ (orange) hypotheses for $f_{\min}=120\,\mathrm{Hz}$. Contours enclose the $90\%$ credible regions, and one-dimensional marginalized posteriors are shown along the diagonal. The two hypotheses yield consistent estimates of the remnant mass, spin, and dominant-mode parameters. The additional $(4,4)$ phenomenological parameters are shown only for the multimode analysis.
    }
    \label{fig:multimode_corner}
\end{figure*}

Figure~\ref{fig:multimode_44} shows the corresponding parameters of the subdominant multipole. Their recovery is less precise, as expected from its smaller contribution to the observed signal. In particular, the uncertainties increase substantially at larger $f_{\min}$, where less information is available to constrain the $(4,4)$ component. Finally, Fig.~\ref{fig:multimode_corner} compares the full posterior distributions of the two hypotheses for $f_{\min}=120\,\mathrm{Hz}$.

\section{Injection study and sensitivity to the inclination}\label{app:injections}

To quantify the expected sensitivity of the \textsc{GreyRing} analysis to the $(4,4)$ multipole of GW250114, and its dependence on the inclination, we analyzed synthetic signals with the same setup used for the real data. The injected waveforms are generated with the numerical-relativity surrogate model \texttt{NRSur7dq4}~\cite{Varma:2019csw}, using the intrinsic parameters of the posterior sample with the highest likelihood among those released by the LVK Collaboration for GW250114~\cite{LIGOScientific:2025rid}. The waveform is generated from $15\,\mathrm{Hz}$, with spins defined at a reference frequency of $20\,\mathrm{Hz}$, and it is aligned so that the peak of the polarization amplitude coincides with the trigger time adopted in the data analysis. We consider two classes of injections, containing either only the $(2,\pm2)$ modes or both the $(2,\pm2)$ and $(4,\pm4)$ modes. Since \texttt{NRSur7dq4} describes precessing binaries, the mode selection is performed in the coorbital frame of the surrogate, and the selected modes do not exactly coincide with inertial-frame multipoles. This does not affect the qualitative conclusions below.

The signals are injected in zero noise, using the same detectors, power spectral densities, and analysis segment as for GW250114, so that the Bayes factors do not depend on a particular noise realization. The extrinsic parameters are fixed to those of the real-data analysis, except for the inclination and the luminosity distance. We take $\iota_{\rm inj}=0.55$, $0.78$, and $0.97$, i.e.\ the median and the bounds of the symmetric 90\% credible interval of the viewing angle $\Theta=\min(\theta_{JN},\pi-\theta_{JN})$ inferred for GW250114 with \texttt{NRSur7dq4}~\cite{LIGOScientific:2025rid}, where $\theta_{JN}$ is the angle between the total angular momentum and the line of sight. The median, $\iota_{\rm inj}=0.78$, coincides with the inclination fixed in the recovery. For each inclination, $d_L$ is rescaled so that the ringdown SNR is the same in the three injections, so that differences in the Bayes factors reflect only the relative contribution of the $(4,4)$ mode, which grows with inclination. The injections are analyzed with the $(2,2)$ and $(2,2)+(4,4)$ \textsc{GreyRing} models, using the same priors as for the real data, Eq.~\eqref{eq:priors}, $f_{\max}=600\,\mathrm{Hz}$, and $f_{\min}\in\{120,140,160,180\}\,\mathrm{Hz}$.

\begin{figure}[t]
    \centering
    \includegraphics[width=\columnwidth]{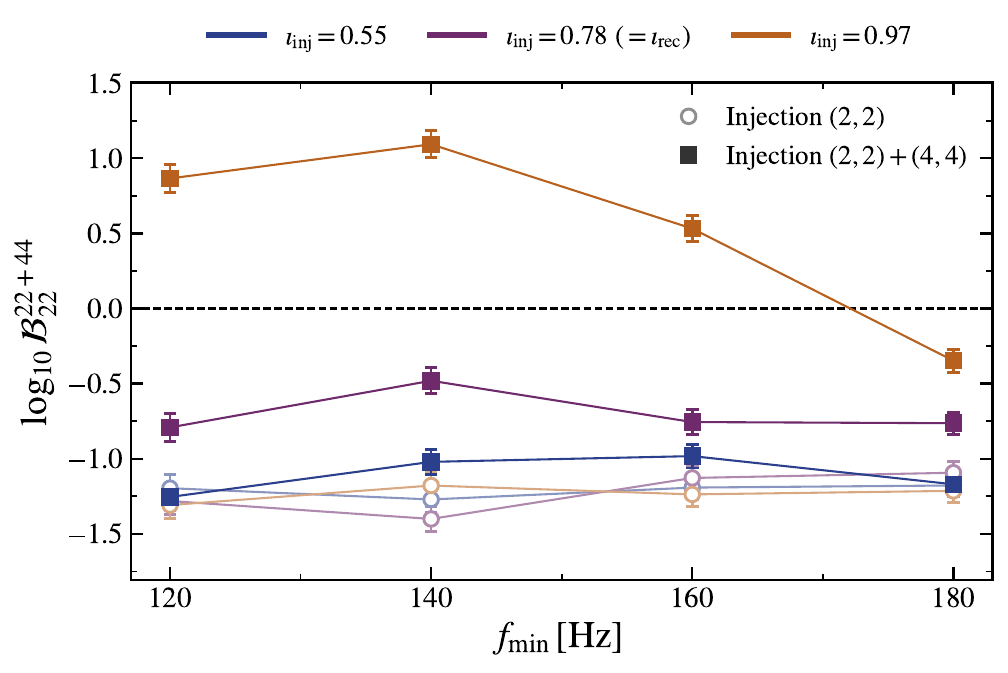}
    \caption{Bayes factor between the $(2,2)+(4,4)$ and $(2,2)$-only \textsc{GreyRing} models as a function of $f_{\min}$, for zero-noise \texttt{NRSur7dq4} injections based on the maximum-likelihood LVK parameters of GW250114. Colors denote the injected inclination $\iota_{\rm inj}$, while the recovery always uses $\iota=0.78$. Open circles refer to injections containing only the $(2,\pm2)$ modes, filled squares to injections containing the $(2,\pm2)$ and $(4,\pm4)$ modes. Lines are drawn to guide the eye, error bars indicate the numerical uncertainties of the evidences, and the dashed line marks equal evidence for the two models.}
    \label{fig:bayes_injection}
\end{figure}

Figure~\ref{fig:bayes_injection} summarizes the results. For injections containing only the $(2,2)$ multipole, the logarithm of the Bayes factor is negative for all inclinations and cutoffs, $\log_{10}\mathcal{B}^{22+44}_{22}\simeq-1.1$ to $-1.4$, reflecting the Occam penalty associated with the additional $(4,4)$ parameters. The analysis therefore does not produce spurious support for the $(4,4)$ multipole when it is absent from the signal.

When the $(4,4)$ multipole is injected, the Bayes factor depends strongly on the inclination, as expected from the scaling $|{}_{-2}Y_{4\pm4}/{}_{-2}Y_{2\pm2}|\propto\sin^2\iota$. For $\iota_{\rm inj}=0.97$ the $(2,2)+(4,4)$ model is preferred, with $\log_{10}\mathcal{B}^{22+44}_{22}\simeq0.9$--$1.1$ for $f_{\min}=120$--$140\,\mathrm{Hz}$, decreasing to $\simeq0.5$ at $160\,\mathrm{Hz}$ and becoming negative at $180\,\mathrm{Hz}$, a trend similar to that observed in the real data. For $\iota_{\rm inj}=0.78$ and $0.55$, instead, the Bayes factor remains negative, $\log_{10}\mathcal{B}^{22+44}_{22}\simeq-0.5$ to $-0.8$ and $\simeq-1.0$ to $-1.25$, respectively. A change of the inclination by $\simeq0.2\,$rad, corresponding to an increase of $\sin^2\iota$ by $\simeq40\%$, is therefore sufficient to move the Bayes factor from a mild preference for the $(2,2)$ model to a clear preference for the $(2,2)+(4,4)$ model.

These results have two implications. First, the Bayes factors obtained for GW250114 are comparable to those of the $\iota_{\rm inj}=0.97$ injection, and larger than expected for the maximum-likelihood \texttt{NRSur7dq4} signal at the inclination fixed in our recovery. Such a difference can arise from the specific noise realization, which is absent in zero-noise injections, and from the uncertainty on the source inclination. Second, since the evidence for the $(4,4)$ multipole is sensitive to $\iota$, fixing the inclination could bias the model comparison. This motivates the free-inclination analysis of GW250114 shown in Fig.~\ref{fig:bayes_factor}, which yields Bayes factors consistent with those obtained with fixed inclination.

\bibliographystyle{apsrev4-1}
\bibliography{biblio}

@article{Teukolsky:1973ha,
    author = "Teukolsky, Saul A.",
    title = "{Perturbations of a rotating black hole. 1. Fundamental equations for gravitational electromagnetic and neutrino field perturbations}",
    doi = "10.1086/152444",
    journal = "Astrophys. J.",
    volume = "185",
    pages = "635--647",
    year = "1973"
}

@article{Teukolsky:1974yv,
    author = "Teukolsky, S. A. and Press, W. H.",
    title = "{Perturbations of a rotating black hole. III - Interaction of the hole with gravitational and electromagnetic radiation}",
    doi = "10.1086/153180",
    journal = "Astrophys. J.",
    volume = "193",
    pages = "443--461",
    year = "1974"
}

@article{Berti:2014fga,
    author = "Berti, Emanuele and Klein, Antoine",
    title = "{Mixing of spherical and spheroidal modes in perturbed Kerr black holes}",
    eprint = "1408.1860",
    archivePrefix = "arXiv",
    primaryClass = "gr-qc",
    doi = "10.1103/PhysRevD.90.064012",
    journal = "Phys. Rev. D",
    volume = "90",
    number = "6",
    pages = "064012",
    year = "2014"
}

@article{Teukolsky:1972my,
    author = "Teukolsky, S. A.",
    title = "{Rotating black holes - separable wave equations for gravitational and electromagnetic perturbations}",
    reportNumber = "OAP-291",
    doi = "10.1103/PhysRevLett.29.1114",
    journal = "Phys. Rev. Lett.",
    volume = "29",
    pages = "1114--1118",
    year = "1972"
}

@article{Rosato:2026moe,
    author = "Rosato, Romeo Felice and De Amicis, Marina and Pani, Paolo",
    title = "{Singular structures and causality of the Schwarzschild Green{\textquoteright}s function in the frequency domain}",
    eprint = "2603.20490",
    archivePrefix = "arXiv",
    primaryClass = "gr-qc",
    doi = "10.1103/58mx-v2wz",
    journal = "Phys. Rev. D",
    volume = "114",
    number = "2",
    pages = "024024",
    year = "2026"
}

@article{Rosato:2026apq,
    author = "Rosato, Romeo Felice and Crescimbeni, Francesco and Yi, Sophia and Berti, Emanuele and Pani, Paolo",
    title = "{Novel Ringdown Tests of General Relativity with Black Hole Graybody Factors}",
    eprint = "2604.11895",
    archivePrefix = "arXiv",
    primaryClass = "gr-qc",
    doi = "10.1103/37g5-r3k8",
    journal = "Phys. Rev. Lett.",
    volume = "137",
    number = "12",
    pages = "121402",
    year = "2026"
}

@article{Crescimbeni:2025ytx,
    author = "Crescimbeni, Francesco and Carullo, Gregorio and Berti, Emanuele and Caneva Santoro, Giada and Cheung, Mark Ho-Yeuk and Pani, Paolo",
    title = "{Accuracy of ringdown models calibrated to numerical relativity simulations}",
    eprint = "2511.02915",
    archivePrefix = "arXiv",
    primaryClass = "gr-qc",
    doi = "10.1103/wdqf-11xc",
    journal = "Phys. Rev. D",
    volume = "113",
    number = "12",
    pages = "124026",
    year = "2026"
}

@article{Rosato:2025ulx,
    author = "Rosato, Romeo Felice and Yi, Sophia and Berti, Emanuele and Pani, Paolo",
    title = "{Modeling the frequency-domain ringdown amplitude of comparable-mass mergers with greybody factors}",
    eprint = "2512.15877",
    archivePrefix = "arXiv",
    primaryClass = "gr-qc",
    doi = "10.1103/jqgb-mfg1",
    journal = "Phys. Rev. D",
    volume = "113",
    number = "6",
    pages = "064060",
    year = "2026"
}

@article{LIGOScientific:2025wao,
    author = "Abac, A. G. and others",
    collaboration = "LIGO Scientific, Virgo, KAGRA",
    title = "{Black Hole Spectroscopy and Tests of General Relativity with GW250114}",
    eprint = "2509.08099",
    archivePrefix = "arXiv",
    primaryClass = "gr-qc",
    reportNumber = "LIGO P2500461",
    doi = "10.1103/6c61-fm1n",
    journal = "Phys. Rev. Lett.",
    volume = "136",
    number = "4",
    pages = "041403",
    year = "2026"
}

@article{Tangphati:2026alx,
    author = "Tangphati, Takol and Banerjee, Ayan",
    title = "{Kerr greybody factors in spherical multipoles: time-domain scattering and mode mixing in numerical-relativity ringdowns}",
    eprint = "2611.39781",
    archivePrefix = "arXiv",
    primaryClass = "gr-qc",
    month = "11",
    year = "2026"
}

@article{Rosato:2024arw,
    author = "Rosato, Romeo Felice and Destounis, Kyriakos and Pani, Paolo",
    title = "{Ringdown stability: Graybody factors as stable gravitational-wave observables}",
    eprint = "2406.01692",
    archivePrefix = "arXiv",
    primaryClass = "gr-qc",
    doi = "10.1103/PhysRevD.110.L121501",
    journal = "Phys. Rev. D",
    volume = "110",
    number = "12",
    pages = "L121501",
    year = "2024"
}

@article{Rosato:2025byu,
    author = "Rosato, Romeo Felice and Biswas, Shauvik and Chakraborty, Sumanta and Pani, Paolo",
    title = "{Greybody factors, reflectionless scattering modes, and echoes of ultracompact horizonless objects}",
    eprint = "2501.16433",
    archivePrefix = "arXiv",
    primaryClass = "gr-qc",
    doi = "10.1103/PhysRevD.111.084051",
    journal = "Phys. Rev. D",
    volume = "111",
    number = "8",
    pages = "084051",
    year = "2025"
}

@article{Rosato:2025lxb,
    author = "Rosato, Romeo Felice and Biswas, Shauvik and Chakraborty, Sumanta and Pani, Paolo",
    title = "{Excitation factors for horizonless compact objects: Long-lived modes, echoes, and greybody factors}",
    eprint = "2511.08692",
    archivePrefix = "arXiv",
    primaryClass = "gr-qc",
    doi = "10.1103/v7pv-y3qy",
    journal = "Phys. Rev. D",
    volume = "113",
    number = "8",
    pages = "084002",
    year = "2026"
}

@article{Oshita:2022pkc,
    author = "Oshita, Naritaka",
    title = "{Thermal ringdown of a Kerr black hole: overtone excitation, Fermi-Dirac statistics and greybody factor}",
    eprint = "2208.02923",
    archivePrefix = "arXiv",
    primaryClass = "gr-qc",
    reportNumber = "RIKEN-iTHEMS-Report-22",
    doi = "10.1088/1475-7516/2023/04/013",
    journal = "JCAP",
    volume = "04",
    pages = "013",
    year = "2023"
}

@article{Oshita:2023cjz,
    author = "Oshita, Naritaka",
    title = "{Greybody factors imprinted on black hole ringdowns: An alternative to superposed quasinormal modes}",
    eprint = "2309.05725",
    archivePrefix = "arXiv",
    primaryClass = "gr-qc",
    reportNumber = "YITP-23-111, RIKEN-iTHEMS-Report-23",
    doi = "10.1103/PhysRevD.109.104028",
    journal = "Phys. Rev. D",
    volume = "109",
    number = "10",
    pages = "104028",
    year = "2024"
}

@article{Okabayashi:2024qbz,
    author = "Okabayashi, Kazumasa and Oshita, Naritaka",
    title = "{Greybody factors imprinted on black hole ringdowns. II. Merging binary black holes}",
    eprint = "2403.17487",
    archivePrefix = "arXiv",
    primaryClass = "gr-qc",
    reportNumber = "YITP-24-35, RIKEN-iTHEMS-Report-24",
    doi = "10.1103/PhysRevD.110.064086",
    journal = "Phys. Rev. D",
    volume = "110",
    number = "6",
    pages = "064086",
    year = "2024"
}

@article{Oshita:2024fzf,
    author = "Oshita, Naritaka and Takahashi, Kazufumi and Mukohyama, Shinji",
    title = "{Stability and instability of the black hole greybody factors and ringdowns against a small-bump correction}",
    eprint = "2406.04525",
    archivePrefix = "arXiv",
    primaryClass = "gr-qc",
    reportNumber = "YITP-24-69, IPMU24-0025, RIKEN-iTHEMS-Report-24",
    doi = "10.1103/PhysRevD.110.084070",
    journal = "Phys. Rev. D",
    volume = "110",
    number = "8",
    pages = "084070",
    year = "2024"
}

@article{Vishveshwara:1970zz,
    author = "Vishveshwara, C. V.",
    title = "{Scattering of Gravitational Radiation by a Schwarzschild Black-hole}",
    doi = "10.1038/227936a0",
    journal = "Nature",
    volume = "227",
    pages = "936--938",
    year = "1970"
}

@article{Press:1971wr,
    author = "Press, William H.",
    title = "{Long Wave Trains of Gravitational Waves from a Vibrating Black Hole}",
    reportNumber = "OAP-262",
    doi = "10.1086/180849",
    journal = "Astrophys. J. Lett.",
    volume = "170",
    pages = "L105--L108",
    year = "1971"
}

@article{Chandrasekhar:1975zza,
    author = "Chandrasekhar, S. and Detweiler, Steven L.",
    title = "{The quasi-normal modes of the Schwarzschild black hole}",
    doi = "10.1098/rspa.1975.0112",
    journal = "Proc. Roy. Soc. Lond. A",
    volume = "344",
    pages = "441--452",
    year = "1975"
}

@article{Kokkotas:1999bd,
    author = "Kokkotas, Kostas D. and Schmidt, Bernd G.",
    title = "{Quasinormal modes of stars and black holes}",
    eprint = "gr-qc/9909058",
    archivePrefix = "arXiv",
    doi = "10.12942/lrr-1999-2",
    journal = "Living Rev. Rel.",
    volume = "2",
    pages = "2",
    year = "1999"
}

@article{Berti:2009kk,
    author = "Berti, Emanuele and Cardoso, Vitor and Starinets, Andrei O.",
    title = "{Quasinormal modes of black holes and black branes}",
    eprint = "0905.2975",
    archivePrefix = "arXiv",
    primaryClass = "gr-qc",
    doi = "10.1088/0264-9381/26/16/163001",
    journal = "Class. Quant. Grav.",
    volume = "26",
    pages = "163001",
    year = "2009"
}

@article{Nollert:1996rf,
    author = "Nollert, Hans-Peter",
    title = "{About the significance of quasinormal modes of black holes}",
    eprint = "gr-qc/9602032",
    archivePrefix = "arXiv",
    doi = "10.1103/PhysRevD.53.4397",
    journal = "Phys. Rev. D",
    volume = "53",
    pages = "4397--4402",
    year = "1996"
}

@article{Jaramillo:2020tuu,
    author = "Jaramillo, Jos{\'e} Luis and Panosso Macedo, Rodrigo and Al Sheikh, Lamis",
    title = "{Pseudospectrum and Black Hole Quasinormal Mode Instability}",
    eprint = "2004.06434",
    archivePrefix = "arXiv",
    primaryClass = "gr-qc",
    doi = "10.1103/PhysRevX.11.031003",
    journal = "Phys. Rev. X",
    volume = "11",
    number = "3",
    pages = "031003",
    year = "2021"
}

@article{Cheung:2021bol,
    author = "Cheung, Mark Ho-Yeuk and Destounis, Kyriakos and Macedo, Rodrigo Panosso and Berti, Emanuele and Cardoso, Vitor",
    title = "{Destabilizing the Fundamental Mode of Black Holes: The Elephant and the Flea}",
    eprint = "2111.05415",
    archivePrefix = "arXiv",
    primaryClass = "gr-qc",
    doi = "10.1103/PhysRevLett.128.111103",
    journal = "Phys. Rev. Lett.",
    volume = "128",
    number = "11",
    pages = "111103",
    year = "2022"
}

@article{Kelly:2012nd,
    author = "Kelly, Bernard J. and Baker, John G.",
    title = "{Decoding mode mixing in black-hole merger ringdown}",
    eprint = "1212.5553",
    archivePrefix = "arXiv",
    primaryClass = "gr-qc",
    doi = "10.1103/PhysRevD.87.084004",
    journal = "Phys. Rev. D",
    volume = "87",
    number = "8",
    pages = "084004",
    year = "2013"
}

@article{Dreyer:2003bv,
    author = "Dreyer, Olaf and Kelly, Bernard J. and Krishnan, Badri and Finn, Lee Samuel and Garrison, David and Lopez-Aleman, Ramon",
    title = "{Black hole spectroscopy: Testing general relativity through gravitational wave observations}",
    eprint = "gr-qc/0309007",
    archivePrefix = "arXiv",
    doi = "10.1088/0264-9381/21/4/003",
    journal = "Class. Quant. Grav.",
    volume = "21",
    pages = "787--804",
    year = "2004"
}

@article{Berti:2005ys,
    author = "Berti, Emanuele and Cardoso, Vitor and Will, Clifford M.",
    title = "{On gravitational-wave spectroscopy of massive black holes with the space interferometer LISA}",
    eprint = "gr-qc/0512160",
    archivePrefix = "arXiv",
    doi = "10.1103/PhysRevD.73.064030",
    journal = "Phys. Rev. D",
    volume = "73",
    pages = "064030",
    year = "2006"
}

@article{Berti:2025hly,
    author = "Berti, Emanuele and others",
    editor = "Berti, Emanuele and Cardoso, Vitor and Carullo, Gregorio",
    title = "{Black hole spectroscopy: from theory to experiment}",
    eprint = "2505.23895",
    archivePrefix = "arXiv",
    primaryClass = "gr-qc",
    reportNumber = "RUP-25-10; YITP-25-64; RIKEN-iTHEMS-Report-25",
    doi = "10.1088/1361-6382/ae59e2",
    journal = "Class. Quant. Grav.",
    volume = "43",
    number = "12",
    pages = "123001",
    year = "2026"
}

@article{Giesler:2019uxc,
    author = "Giesler, Matthew and Isi, Maximiliano and Scheel, Mark A. and Teukolsky, Saul",
    title = "{Black Hole Ringdown: The Importance of Overtones}",
    eprint = "1903.08284",
    archivePrefix = "arXiv",
    primaryClass = "gr-qc",
    doi = "10.1103/PhysRevX.9.041060",
    journal = "Phys. Rev. X",
    volume = "9",
    number = "4",
    pages = "041060",
    year = "2019"
}

@article{Cheung:2023vki,
    author = "Cheung, Mark Ho-Yeuk and Berti, Emanuele and Baibhav, Vishal and Cotesta, Roberto",
    title = "{Extracting linear and nonlinear quasinormal modes from black hole merger simulations}",
    eprint = "2310.04489",
    archivePrefix = "arXiv",
    primaryClass = "gr-qc",
    doi = "10.1103/PhysRevD.109.044069",
    journal = "Phys. Rev. D",
    volume = "109",
    number = "4",
    pages = "044069",
    year = "2024",
    note = "[Erratum: Phys.Rev.D 110, 049902 (2024), Erratum: Phys.Rev.D 112, 049901 (2025)]"
}

@article{LIGOScientific:2016aoc,
    author = "Abbott, B. P. and others",
    collaboration = "LIGO Scientific, Virgo",
    title = "{Observation of Gravitational Waves from a Binary Black Hole Merger}",
    eprint = "1602.03837",
    archivePrefix = "arXiv",
    primaryClass = "gr-qc",
    reportNumber = "LIGO-P150914",
    doi = "10.1103/PhysRevLett.116.061102",
    journal = "Phys. Rev. Lett.",
    volume = "116",
    number = "6",
    pages = "061102",
    year = "2016"
}

@article{Isi:2019aib,
    author = "Isi, Maximiliano and Giesler, Matthew and Farr, Will M. and Scheel, Mark A. and Teukolsky, Saul A.",
    title = "{Testing the no-hair theorem with GW150914}",
    eprint = "1905.00869",
    archivePrefix = "arXiv",
    primaryClass = "gr-qc",
    reportNumber = "LIGO-P1900135",
    doi = "10.1103/PhysRevLett.123.111102",
    journal = "Phys. Rev. Lett.",
    volume = "123",
    number = "11",
    pages = "111102",
    year = "2019"
}

@article{Capano:2021etf,
    author = "Capano, Collin D. and Cabero, Miriam and Westerweck, Julian and Abedi, Jahed and Kastha, Shilpa and Nitz, Alexander H. and Wang, Yi-Fan and Nielsen, Alex B. and Krishnan, Badri",
    title = "{Multimode Quasinormal Spectrum from a Perturbed Black Hole}",
    eprint = "2105.05238",
    archivePrefix = "arXiv",
    primaryClass = "gr-qc",
    doi = "10.1103/PhysRevLett.131.221402",
    journal = "Phys. Rev. Lett.",
    volume = "131",
    number = "22",
    pages = "221402",
    year = "2023"
}

@article{LIGOScientific:2025rid,
    author = "Abac, A. G. and others",
    collaboration = "LIGO Scientific, Virgo, KAGRA",
    title = "{GW250114: Testing Hawking{\textquoteright}s Area Law and the Kerr Nature of Black Holes}",
    eprint = "2509.08054",
    archivePrefix = "arXiv",
    primaryClass = "gr-qc",
    reportNumber = "LIGO-P2500421",
    doi = "10.1103/kw5g-d732",
    journal = "Phys. Rev. Lett.",
    volume = "135",
    number = "11",
    pages = "111403",
    year = "2025"
}

@article{Scheel:2025jct,
    author = "Scheel, Mark A. and others",
    title = "{The SXS collaboration{\textquoteright}s third catalog of binary black hole simulations}",
    eprint = "2505.13378",
    archivePrefix = "arXiv",
    primaryClass = "gr-qc",
    doi = "10.1088/1361-6382/adfd34",
    journal = "Class. Quant. Grav.",
    volume = "42",
    number = "19",
    pages = "195017",
    year = "2025"
}

@article{LIGOScientific:2019lzm,
    author = "Abbott, Rich and others",
    collaboration = "LIGO Scientific, Virgo",
    title = "{Open data from the first and second observing runs of Advanced LIGO and Advanced Virgo}",
    eprint = "1912.11716",
    archivePrefix = "arXiv",
    primaryClass = "gr-qc",
    reportNumber = "LIGO-P1900206",
    doi = "10.1016/j.softx.2021.100658",
    journal = "SoftwareX",
    volume = "13",
    pages = "100658",
    year = "2021"
}

@article{Ashton:2018jfp,
    author = "Ashton, Gregory and others",
    title = "{BILBY: A user-friendly Bayesian inference library for gravitational-wave astronomy}",
    eprint = "1811.02042",
    archivePrefix = "arXiv",
    primaryClass = "astro-ph.IM",
    doi = "10.3847/1538-4365/ab06fc",
    journal = "Astrophys. J. Suppl.",
    volume = "241",
    number = "2",
    pages = "27",
    year = "2019"
}

@article{Brito:2018rfr,
    author = "Brito, Richard and Buonanno, Alessandra and Raymond, Vivien",
    title = "{Black-hole Spectroscopy by Making Full Use of Gravitational-Wave Modeling}",
    eprint = "1805.00293",
    archivePrefix = "arXiv",
    primaryClass = "gr-qc",
    doi = "10.1103/PhysRevD.98.084038",
    journal = "Phys. Rev. D",
    volume = "98",
    number = "8",
    pages = "084038",
    year = "2018"
}

@article{Brito:2015oca,
    author = "Brito, Richard and Cardoso, Vitor and Pani, Paolo",
    title = "{Superradiance}: {New Frontiers in Black Hole
Physics}",
    eprint = "1501.06570",
    archivePrefix = "arXiv",
    primaryClass = "gr-qc",
    doi = "10.1007/978-3-319-19000-6",
    journal = "Lect. Notes Phys.",
    volume = "906",
    pages = "pp.1--237",
    year = "2015"
}

@article{Barausse:2014tra,
    author = "Barausse, Enrico and Cardoso, Vitor and Pani, Paolo",
    title = "{Can environmental effects spoil precision gravitational-wave astrophysics?}",
    eprint = "1404.7149",
    archivePrefix = "arXiv",
    primaryClass = "gr-qc",
    doi = "10.1103/PhysRevD.89.104059",
    journal = "Phys. Rev. D",
    volume = "89",
    number = "10",
    pages = "104059",
    year = "2014"
}

@article{Speagle:2019ivv,
    author = "Speagle, Joshua S.",
    title = "{dynesty: a dynamic nested sampling package for estimating Bayesian posteriors and evidences}",
    eprint = "1904.02180",
    archivePrefix = "arXiv",
    primaryClass = "astro-ph.IM",
    doi = "10.1093/mnras/staa278",
    journal = "Mon. Not. Roy. Astron. Soc.",
    volume = "493",
    number = "3",
    pages = "3132--3158",
    year = "2020"
}

@article{Varma:2019csw,
    author = "Varma, Vijay and Field, Scott E. and Scheel, Mark A. and Blackman, Jonathan and Gerosa, Davide and Stein, Leo C. and Kidder, Lawrence E. and Pfeiffer, Harald P.",
    title = "{Surrogate models for precessing binary black hole simulations with unequal masses}",
    eprint = "1905.09300",
    archivePrefix = "arXiv",
    primaryClass = "gr-qc",
    doi = "10.1103/PhysRevResearch.1.033015",
    journal = "Phys. Rev. Research.",
    volume = "1",
    pages = "033015",
    year = "2019"
}
\end{document}